\UseRawInputEncoding
\documentclass[twocolumn,           
               showpacs,            
               nopreprintnumbers,     
               aps,                 
               prd,          	    
               letterpaper,             
              groupeaddress,      
               nofootinbib,         
               tightenlines,        
               floats,floatfix,      
               showkeys
               ]{revtex4-1}
               
\usepackage[toc,page]{appendix}
\usepackage{graphicx}
\usepackage{dcolumn}
\usepackage{bm}
\usepackage{amsmath}
\usepackage{amsfonts,amssymb}
\usepackage{soul}
\usepackage{color}
\definecolor{v}{rgb}{0.6, 0.2, 0.8} 
\definecolor{MAGA}{rgb}{0.1, 0.43, 0.75}
\definecolor{jm}{rgb}{0.13, 0.48, 0.64}

\usepackage{xcolor}
\usepackage{enumerate}
\usepackage{float}
\usepackage{subfigure}
\usepackage{multirow,tabularx, booktabs}

\usepackage{placeins}

\usepackage{orcidlink}

\usepackage{silence}
\begin{document}

\title{Particle Production and Characteristic Energy Scales of Dynamical Dark Energy in Unimodular Gravity with Implications for Primordial Black Holes Evaporation}

\newcommand{\orcidauthorA}{0000-0002-6356-8870} 
\newcommand{\orcidauthorB}{0009-0009-4311-5581} 
\newcommand{\orcidauthorD}{0000-0003-0405-9344} 
\newcommand{\orcidauthorE}{0000-0001-7714-0704} 

\author{Miguel A. Garc\'ia-Aspeitia$^1$\orcidlink{\orcidauthorA}}
\email{angel.garcia@ibero.mx, corresponding author}

\author{Aurora L. Galeana-Mu\~noz$^1$\orcidlink{\orcidauthorB}}
\email{aurora.galeana@ibero.mx}

\author{A. Hern\'andez-Almada$^2$\orcidlink{\orcidauthorD}}
\email{ahalmada@uaq.mx}

\author{H. Mart\'inez-Huerta$^3$\orcidlink{\orcidauthorE}}
\email{humberto.martinezhuerta@udem.edu}

\affiliation{$^1$ Depto. de F\'isica y Matem\'aticas, Universidad Iberoamericana Ciudad de M\'exico, Prolongaci\'on Paseo \\ de la Reforma 880, Ciudad de M\'exico, 01219, M\'exico.}

\affiliation{$^2$ Facultad de Ingenier\'ia, Universidad Aut\'onoma de Quer\'etaro, Centro Universitario Cerro de las Campanas, 76010, Santiago de Quer\'etaro, M\'exico.}

\affiliation{$^3$Departamento de F\'isica y Matem\'aticas, Universidad de Monterrey, Av. Morones Prieto 4500,
San Pedro Garza Garc\'ia 66238, Nuevo Le\'on, M\'exico}

\begin{abstract}
A recent study \cite{Alcantara-Perez:2023jbv} proposes that dark energy could be composed of bosonic particles with a fingerprint temperature on the order of MeV. In this vein, this paper explores this idea and extends the results. First, we use a compatible theory for a constant emission, which in this case is unimodular gravity. Thus, we use the sudden-transfer model, and following the same steps as in \cite{Alcantara-Perez:2023jbv}, we deduce the temperature of the emitted bosons, which again lies in the MeV region and coincides with the previous result. Hereafter, using unimodular gravity, we construct a generalization of the sudden-transfer model that describes dynamical dark energy and allows for particle production. To estimate the energy value, we constrain the free parameters of a generalization of the sudden-transfer model using cosmological data, concluding that the emission region is on the GeV scale, two orders of magnitude different from the constant case. Finally, we explore Hawking evaporation of primordial black holes as a possible astrophysical realization of the proposed particle-production mechanism. Assuming a monochromatic population, we estimate the characteristic properties of primordial black holes and estimate the conditions required to match the present-day particle-production rate inferred from the cosmological diffusion term, providing a quantitative target for future astrophysical investigations.
\end{abstract} 
\pacs{Dark energy, cosmology, primordial black holes.}
\maketitle

\section{Introduction}

In recent years, new astrophysical and cosmological observations have revealed that we know very little about the entity that accelerates the Universe. Some observations suggest that it is a cosmological constant, but later, with other observations, suggest an evolving dark energy with the capability to transit between a phantom field, cosmological constant, and finishing in a quintessence \cite{DESI:2024hhd,DESI:2025zgx}. To know for sure is that our Universe is in an accelerated stage, having a de Sitter space-time structure \cite{Riess:1998,Perlmutter:1999}, but we do not know if we are dealing with a new field or with a modification to General Relativity (GR). 
But from the scratch, assuming that GR is the theory to sustain the Universe acceleration and assuming that the hypothesis of homogenity and isotropy is correct, i.e. the cosmological principle at large scales is sustained, theoretically, we know that the equation of state of the fluid must demand $w<-1/3$ being not easy to interpret under a field theory of particles, except if we use a scalar field. Indeed, the best candidate until now is the cosmological constant, with the equation of state $w=-1$. However, quantum vacuum fluctuations tackled using quantum field theory, diverge for large values of frequencies, meanwhile, under an appropriate cut-off the result is of the order $\sim m_p^4$, being $m_p$ de Planck mass, meanwhile observations remark values of $\sim10^{-10}$eV$^4$ \cite{Zeldovich,Weinberg}, having a discrepancies of at least $\sim120$ orders of magnitude. Being the biggest tension in human science.
However, despite this situation, the cosmological constant is still one of the main pillars of the well-known concordance model, also called the $\Lambda$-Cold Dark Matter ($\Lambda$CDM) model. Having the capability to understand diverse epochs in the evolution of the Universe.

However, other alarms have been sounded, revealing cracks in our standard cosmological model. The main crack is a discrepancy in the Hubble constant measurement by various methods. For example, through local measurements by supernovaes of the Ia Type (SNIa) and global methods like cosmic microwave background radiation (CMB), reveals more than $5\sigma$ tension in the measurement of $H_0$ \cite{DiValentino:2021izs,Motta:2021hvl, Bamba_2012,DiValentino:2020vhf,DiValentino:2020zio,DiValentino:2020vvd,DiValentino:2020srs,Perivolaropoulos:2021jda,Abdalla:2022yfr}. Of course, this tension, could be caused by problems in our measurement methods \cite{CosmoVerseNetwork:2025alb} or by an exotic situation, where the cosmological constant must be replaced by a dynamical dark energy. Indeed, recent observations by the Dark Energy Spectroscopic Instrument (DESI) suggest a dynamical dark energy instead of a cosmological constant \cite{DESI:2025zgx}. 
Other cracks like doubts about the cosmological principle, tension in $\sigma_8$, the age of the Universe, among others, have emerged, pointing to the necessity of a change of paradigm beyond $\Lambda$CDM.

In this study, we present a particle-creation model to understand the Universe's acceleration. In this case, it is possible to calculate the current values of energy density by understanding the relation between the particle number and its connection with the emission and absorption rates in a de Sitter evolution, using Weinberg's equation \cite{weinberg1972gravitation}. During the process of particle creation, a term in our equations remains unabsorbed by the medium that could generate an accelerated expansion. Thus, we reproduce the results obtained in \cite{Alcantara-Perez:2023jbv} and extend them. Additionally, we reconcile continuous particle creation with a theory beyond general relativity. In this case, the theory is unimodular gravity \cite{Ellis:2010uc}, which is compatible with particle creation because it violates the traditional form of the energy-momentum tensor. Therefore, we use the simplest model, dubbed, the sudden transfer model, which matches the unimodular field equations. We perform the same exercise in this context, obtaining the same result as in the standard cosmological model, i.e., gamma-ray emission in the MeV region. Moreover, we extend the sudden transfer model by adding a hyperbolic function; thus, the injected energy density is now a function of $z$ having a dynamical "dark energy”. When we perform the same exercise as in the previous two cases, we obtain an emitted energy at GeV scales at $z=0$. Marking a difference between a constant or dynamical injection of energy. Additionally, the cosmology of the sudden transfer model generalized is studied, constraining its free parameters through datasamples of cosmic chronometers, type Ia Supernovae, hydrogen II galaxies and intermediate-luminosity quasars. Finally, we explore Hawking evaporation of primordial black holes as a possible astrophysical mechanism for particle production in the effective bosonic sector. Assuming a monochromatic population of primordial black holes, we use the characteristic energy scales inferred from the cosmological analysis of the Generalized Sudden Transfer (GST) model to estimate their masses, luminosities, remaining evaporation lifetimes, and associated particle-production rates. We further investigate the conditions under which these rates could be comparable to those inferred from the cosmological diffusion term and discuss the corresponding observational implications.

The outline of the paper is as follows: In Sec. \ref{sec:temperature}, we explain the details of the model, focusing on the derivation of the temperature associated with the dark energy term. Sec. \ref{sec:unimodular cosmology} presents a theory compatible with constant particle emission; it explores the sudden transfer model and establishes constraints on particle energy. In this vein, the sudden transfer model is extended, constructing a cosmology and also establishing constraints on the particles emitted into the Universe. Sec. \ref{sec:constraints} is dedicated to using different data samples in order to constrain the theory exposed in this document. Additionally, Sec. \ref{sec:Astrophysics} explores the astrophysical implications of the proposed particle-production framework, considering Hawking evaporation of primordial black holes as a possible realization of the energy injection mechanism and discussing its potential to be tested against independent astrophysical observations. Finally, we present our conclusions and discussion in Sec. \ref{sec:conclusions}. We henceforth use units in which $\hbar=c=k_B=1$.

\section{The Dark Energy Temperature: a Revision and Extension} \label{sec:temperature}

The following calculations were treated previously in \cite{Alcantara-Perez:2023jbv}. Thus, we revisit and extend the results in this section as follows:

For a continuous creation of particles on a de Sitter space-time, we have an expression of the particle number $n(\nu)$ proposed by Weinberg \cite{weinberg1972gravitation} as
\begin{eqnarray}
    &&n(\nu)=8\pi\nu^2\int_{\nu}^{\infty} \frac{\zeta(\nu')}{H_0 \nu'}\exp\Big(-\int_\nu^{\nu'}\frac{d\nu''}{H_0\nu''}[\sigma(\nu'')\nonumber\\&&-\zeta(\nu'')]\Big)d\nu'', \label{one}
\end{eqnarray}
where $8\pi\nu^2\zeta(\nu)d\nu$ is the emission rate per unit volume ratio between frequency $\nu$ and $\nu+d\nu$, $\sigma(\nu)$ is the absorption rate of the particles and $H_0$ is the Hubble constant.
Differentiating Eq. \eqref{one}, it is possible to obtain the following equation
\begin{eqnarray}
    \zeta(\nu)=\frac{n(\nu)\sigma(\nu)}{8\pi\nu^2+n(\nu)}+\left[2n(\nu)-\nu\frac{dn(\nu)}{d\nu}\right]\frac{H_0}{8\pi\nu^2+n(\nu)}.
\end{eqnarray}
If we assume a Planckian number distribution as $n(\nu)=8\pi\nu^2[\exp(\nu/T_0)-1]^{-1}$, where $T_0$ is a fixed temperature, we have the expression
\begin{eqnarray}
    \zeta(\nu)=\exp(-\nu/T_0)\sigma(\nu)+\left(\frac{H_0}{T_0}\right)\frac{\nu}{\exp(\nu/T_0)-1}.
\end{eqnarray}
The first term consists of the well-known Einstein emission-absorption term, whereas the second term is a function of cosmology through the value of $H_0$. At frequencies that tends to zero $\nu\to0$, previous expression takes the form 
\begin{equation}
\zeta(0)=\sigma(0)+H_0.
\end{equation}
In this case, we have a purely cosmological continuous creation of photons, unrelated to any absorption processes, with $H_0$ energy\footnote{Here we assume that the relation $H_0=1.34\times10^{-32}h{\rm eV}$ is in terms of eV instead of km/s/Mpc and $h$ is the dimensionless Hubble constant.}.  

Focusing our attention only on the second term, the energy density can be calculated through the integral
\begin{eqnarray}
    \bar{\rho}=\frac{g}{(2\pi)^3}\int_{\Omega}\int_0^{\infty}\nu^2\zeta(\nu)d\nu d\Omega=\frac{g\pi^2}{30}H_0T^3_0, \label{eq:rho}
\end{eqnarray}
being $g$ the relativistic degrees of freedom and $\Omega$ the solid angle. In the case of bosons like photons, we have $g=2$, and for scalar bosons we have $g=1$.

\subsection{The temperature for the cosmological constant of $\Lambda$CDM model}

Here we work under the $\Lambda$CDM model assuming the Einstein's field equations. Thus, our hypothesis here is that the term corresponds to the density energy of cosmological constant, i.e. we propose the following connection

\begin{equation}
    \bar{\rho}\equiv\rho_{0\Lambda}=\frac{3H_0^2m_p^2}{8\pi}\Omega_{0\Lambda},
\end{equation}
where $\Omega_{0\Lambda}$ is the cosmological constant parameter and $m_p$ is the Planck mass. Thus, we have a temperature for the dark energy particles \cite{Alcantara-Perez:2023jbv} as
\begin{equation}
    T_0^3=\frac{45m_p^2H_0\Omega_{0\Lambda}}{4\pi^3 g}. \label{eq:temperature1}
\end{equation}
Notice that $\Omega_{0\Lambda}$ depends on the cosmological model, in this case, the $\Lambda$CDM model. 

As an example: We assume the standard cosmological model $\Lambda$CDM, where $\Omega_{0\Lambda}\simeq 0.689$, $h=0.676$ \cite{Planck:2018} and $g=2$ (a boson like photons), the value of the temperature from Eq. \eqref{eq:temperature1} is $T_0\simeq55.2$~MeV, whose order of magnitude is in agreement with the result presented in \cite{Alcantara-Perez:2023jbv}. For $g=1$ (a boson, like a scalar field), the value changes at $T_0\simeq 69.5$MeV.

\subsection{Microphysical interpretation of the dark-energy boson} \label{sec:microandcosmology}

In this subsection, we explore the minimal thermodynamic properties associated with the effective bosonic component introduced in the previous section. While the temperature $T_0$ derived in Eq.~\eqref{eq:temperature1} sets a characteristic energy scale of order above $\sim 50\,\mathrm{MeV}$, it is important to clarify the physical interpretation of this quantity in terms of microscopic degrees of freedom.

To this end, we consider a generic bosonic species with mass $m$ and internal degrees of freedom $g$, described by a Bose-Einstein distribution at temperature $T_0$. The number density is given by
\begin{equation}
n(T_0,m) = \frac{g}{2\pi^2} \int_0^\infty \frac{p^2 \, dp}{\exp\left(\frac{\sqrt{p^2 + m^2}}{T_0}\right) - 1}.
\end{equation}
In the relativistic limit ($m \ll T_0$), one has $E \simeq p$, and performing the change of variable $y \equiv p/T_0$, the integral becomes
\begin{equation}
n_{\mathrm{rel}} = \frac{g T_0^3}{2\pi^2} \int_0^\infty \frac{y^2 \, dy}{e^y - 1}.
\end{equation}
The remaining integral is standard and yields $2\zeta(3)$, as expected for a Bose-Einstein distribution with a Planck-like form, leading to
\begin{equation}\label{eq:T3}
n_{\mathrm{rel}} = \frac{g\,\zeta(3)}{\pi^2} T_0^3.
\end{equation}
Here, $\zeta(3) \simeq 1.202$ is the Riemann zeta function evaluated at $s=3$.

Assuming an effective Bose-Einstein distribution ($\rho_{\rm BE}$), the average particle energy in the relativistic limit is
\begin{equation}\label{eq:energy}
\langle E\rangle_{\rm rel}=\frac{\rho_{\rm BE_{\rm rel}}}{n_{\rm rel}}
=\frac{\pi^4}{30\zeta(3)}\,T_0
\simeq 2.7\,T_0,
\end{equation}
where $\rho_{\rm BE_{\rm rel}}$ and $n_{\rm rel}$ denote the standard thermal energy and number densities, respectively. This indicates that the characteristic energy scale of the particles is set by the temperature, but does not necessarily correspond to the particle mass. Therefore, the scale $T_0 \sim 55\,\mathrm{MeV}$ should be interpreted as an effective energy scale of the bosonic sector, rather than a direct measurement of its mass.

To further characterize the thermodynamic behavior of this component, we compute the microscopic equation of state. The pressure is given by
\begin{equation}
P(T_0,m) = \frac{g}{6\pi^2} \int_0^\infty \frac{p^4}{\sqrt{p^2 + m^2}} \frac{dp}{\exp\left(\frac{\sqrt{p^2 + m^2}}{T_0}\right) - 1},
\end{equation}
from which the equation of state parameter follows as
\begin{equation}
w_{\mathrm{micro}} = \frac{P}{\rho_{\mathrm{micro}}},
\end{equation}
where $\rho_{\mathrm{micro}}$ denotes the standard thermal energy density of the bosonic component. This quantity depends only on the ratio $x \equiv m/T_0$. In the relativistic limit ($m \ll T_0$, $x \ll 1$ ), one recovers $w_{\mathrm{micro}} \to 1/3$, while in the non-relativistic limit ($m \gg T_0$, $x \gg 1$), $w_{\mathrm{micro}} \to 0$. 
Hence, the microscopic equation of state of the bosonic component satisfies, 
\begin{equation}
0 \le w_{\rm micro}\le 1/3.
\end{equation}
Therefore, a gas of standard bosonic particles cannot reproduce an equation of state compatible with $w \simeq -1$.

This result suggests that the effective dark-energy behavior in our model does not arise from the intrinsic thermodynamic properties of the bosonic component, but rather from the continuous particle creation process encoded in the diffusion term. In other words, the bosonic sector should be interpreted as an effective degree of freedom associated with the energy injection mechanism, whose macroscopic impact mimics a cosmological constant.

\bigskip

Having characterized the microscopic thermodynamic properties of the bosonic sector, we now turn to the dynamics of particle production. In an expanding universe, the number density of particles satisfies
\begin{equation}\label{eq:gamma0}
\dot{n} + 3Hn = \Gamma_n,
\end{equation}
where the term $3Hn$ accounts for the dilution due to the Hubble expansion, and $\Gamma_n$ represents the number of particles produced per unit volume and time.

\medskip

To estimate the source term $\Gamma_n$, we consider the energy injection associated with particle production. Assuming that the injected energy is predominantly carried by newly produced particles with a characteristic average energy $\langle E \rangle$, the energy injected per unit volume during a time interval $dt$ can be approximated as $d\rho_{\mathrm{inj}} \sim \langle E \rangle,dn_{\mathrm{prod}}$, where $dn_{\mathrm{prod}}$ denotes the number of particles produced per unit physical volume during this interval. Dividing both sides by $dt$ and identifying $\Gamma_n = dn_{\mathrm{prod}}/dt$, we obtain

\begin{equation}\label{eq:gamma}
\Gamma_n \sim \frac{\dot{\rho}_{\mathrm{inj}}}{\langle E \rangle}.
\end{equation}

This relation should be understood as an order-of-magnitude estimate, linking the macroscopic energy injection process with a microscopic particle production rate. It allows us to interpret the diffusion term as an effective source of particle production, whose rate can, in principle, be compared with particle physics processes such as decays or annihilations.

\medskip

In particular, combining Eqs. \eqref{eq:gamma0} and \eqref{eq:gamma} and adopting the average particle energy obtained in Eq. \eqref{eq:energy}, we can also express the evolution of the number density in the relativistic limit,
\begin{equation}
\dot{n} + 3Hn \sim \frac{\dot{\rho}_{\mathrm{inj}}}{2.7T_0}.
\end{equation}

\section{Unimodular Cosmology} \label{sec:unimodular cosmology}

A compatible theory with particle creation is unimodular gravity \cite{Ellis:2010uc,Josset:2016,Garcia-Aspeitia:2019yni}, this is because does not conserve the energy momentum tensor as usual, due that the form of the field equation is

\begin{equation}
    R_{\mu\nu}-\frac{1}{4}g_{\mu\nu}R=\frac{8\pi}{m_p^2}\left(T_{\mu\nu}-\frac{1}{4}g_{\mu\nu}T\right),
\end{equation}
where $G=1/m_p^2$ is the Newton gravitational constant in terms of the Planck mass. Or in Einstein's form
\begin{equation}
    G_{\mu\nu}+\frac{1}{4}\left(R+\frac{8\pi}{m_p^2}T\right)g_{\mu\nu}=\frac{8\pi}{m_p^2}T_{\mu\nu}.
\end{equation}
Notice that the conservation equation is now $32\pi \nabla^{\mu}T_{\mu\nu}=\partial_{\nu}(m_p^2R+8\pi T)$. Indeed, unimodular gravity can be interpreted as a diffusive theory in the case of cosmology \cite{LinaresCedeno:2020uxx}, writing the diffusion term as $8\pi  Q\equiv m_p^2\int J$, being $m_p^2J_{\nu}\equiv8\pi \nabla^{\mu}T_{\mu\nu}$ the corresponding current violation, associated to the unimodular field equation. Thus, the continuity equation now reads as

\begin{equation}
    \dot{\rho}+3H(\rho+p)=-\dot{Q}, \label{eq:densitynonconserved}
\end{equation}
where $\rho$ and $p$ are density and pressure respectively, $H\equiv\dot{a}/a$ is the Hubble parameter and $a$ is the scale factor. It is common that the coupling with $Q$ is only with one of the fluids, in specific with the dark sector (matter or energy). It is hypothesized that the other fluids (baryons, photons, neutrinos) follows the standard relation $ \dot{\rho}_i+3H(\rho_i+p_i)=0$, being the coupling $Q$ null. 

In this vein, several authors propose different behaviors of dark matter and therefore a specific form of $Q$ (see \cite{LinaresCedeno:2020uxx} for several models).

Notice that in this case, we have the following connection
\begin{equation}\label{eq:Q}
Q=-\rho_{inj}\sim-\int\langle E\rangle\Gamma_ndt,
\end{equation}
through the use of equations \eqref{eq:gamma} and \eqref{eq:densitynonconserved}.

\subsection{The temperature for the sudden transfer model}

For example, the sudden transfer model (ST) is one of the simplest cases in the literature \cite{LinaresCedeno:2020uxx} and is compatible with unimodular field equations. Here, the diffusion term takes the form of a constant that suddenly changes from one value to another, dictated by a redshift transition. The expression takes the form \cite{LinaresCedeno:2020uxx}
\begin{equation}
Q_{ST}= -\rho_{inj}= \begin{cases} 
      0, & \text{if } z \geq z^* \\
      \frac{3H_0^2m_p^2}{8\pi }\alpha(1+z^*)^3\Omega_{0dm}, & \text{if } z < z^* \label{eq:Qsudden}
   \end{cases}
\end{equation}
where $\alpha$ is interpreted as the dimensionless diffusion constant controlling the amplitude of the energy transfer and $z^*$ is the characteristic redshift at which the sudden diffusion process takes place.

Thus, matching \eqref{eq:Qsudden} with Eq. \eqref{eq:rho} we obtain a temperature of the particles as

\begin{equation}
    T^3_{0ST}=\left\vert\frac{45H_0m_p^2}{4\pi^3g }\alpha(1+z^*)^3\Omega_{0dm}\right\vert.
\end{equation}
In this case, with the constraints from \cite{LinaresCedeno:2020uxx}, the temperature of the particles is: $T_0\simeq26.9$MeV for $g=2$ and $T_0\simeq33.9$MeV for $g=1$. Notice that the results are in the same order of magnitude as in the $\Lambda$CDM case and compatibles with \cite{Alcantara-Perez:2023jbv}. The similarity in the results can be interpreted because equation \eqref{eq:Qsudden}, related to the injection of energy density, is constant and acts like the term $\Lambda$.

\subsection{The temperature and the cosmology for the generalization of the sudden transfer model}

\begin{figure}
    \includegraphics[width=\columnwidth]{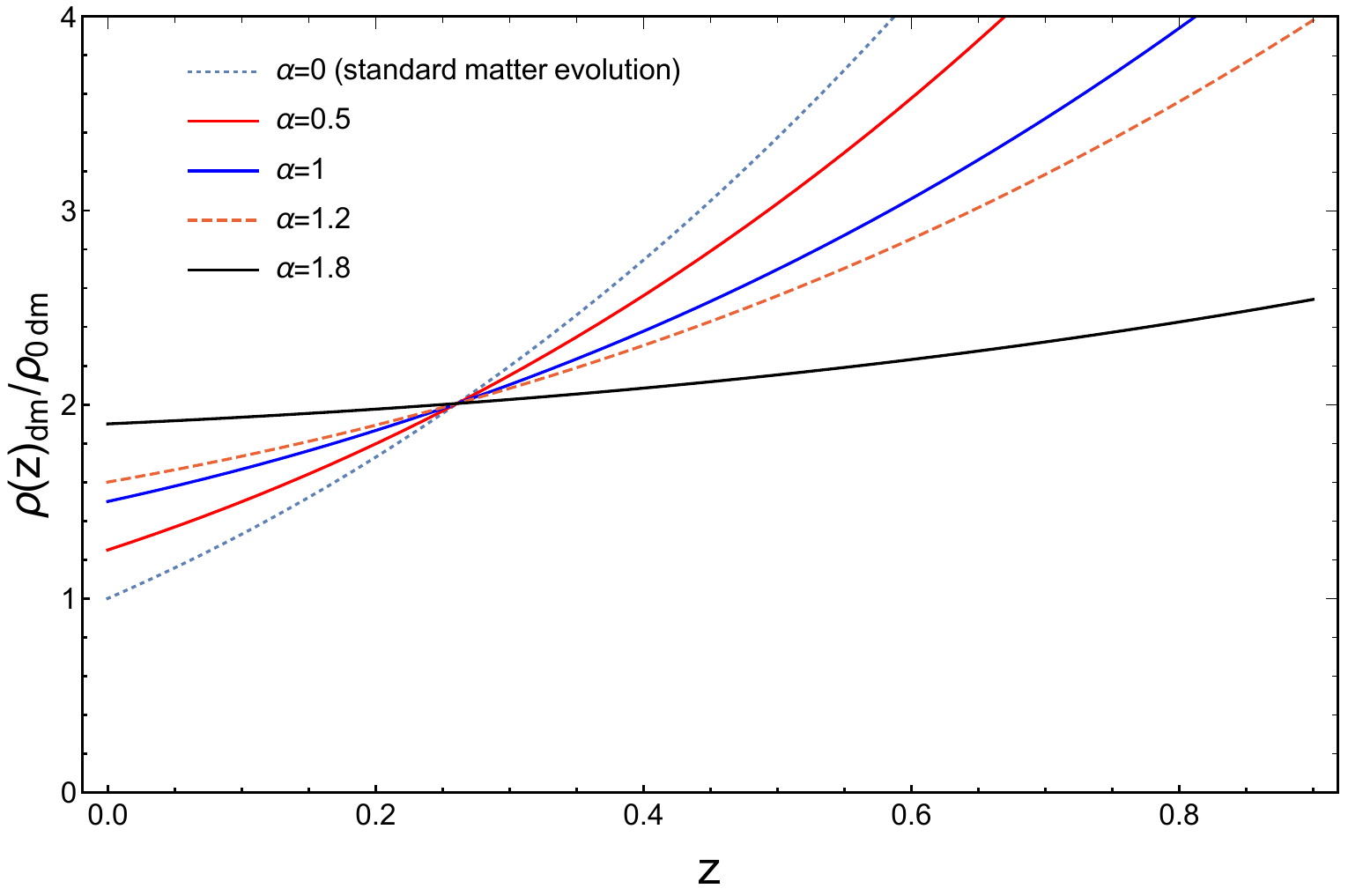}
    \caption{Reconstruction of Eq. \eqref{eq:density_transfer_model}, assuming different values of $\alpha$ and fixing $\mu=0.01$. The standard evolution of matter is recovered when $\alpha=0$.}
    \label{fig:sudden_transfer_model}
\end{figure}

\begin{figure}
    \includegraphics[width=\columnwidth]{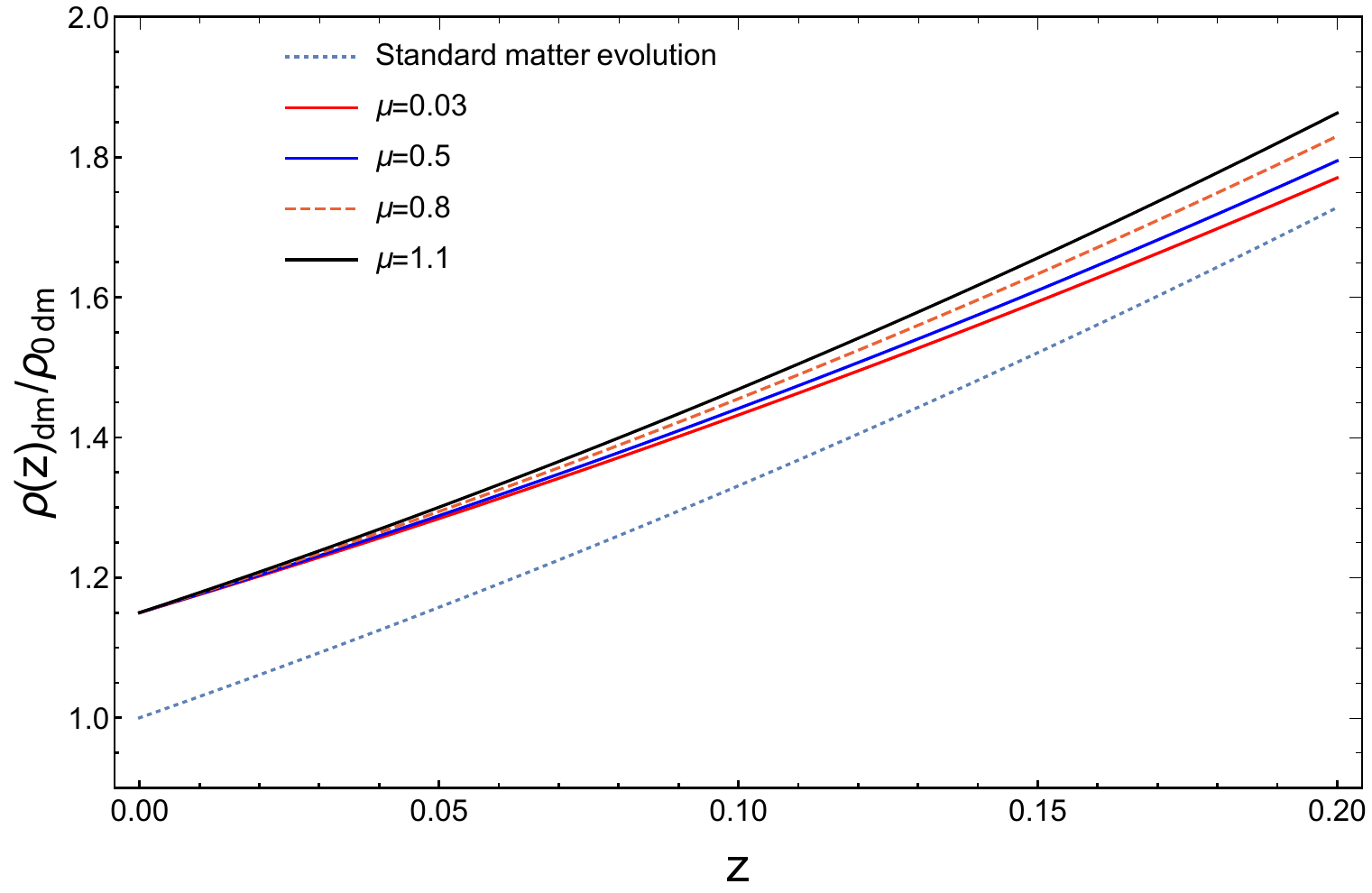}
    \caption{Reconstruction of Eq. \eqref{eq:density_transfer_model}, assuming different values of $\mu$ and fixing $\alpha=0.3$. The standard evolution of matter is recovered also when $\alpha=0$.}
    \label{fig:sudden_transfer_model2}
\end{figure}

Here, we present an improvement through the use of the $\tanh(x)$ function. In this case, instead of having a constant term for $Q$ in the ST model, we now have a dynamical term for $Q$, which now behave like a dynamical dark energy. Thus, it is possible to write the GST model. 

\begin{equation}
   \frac{\rho(z)_{dm}}{\rho_{0dm}}=(1+z)^3\left\lbrace\frac{1}{2}\Big[2-\alpha+\alpha\tanh(\mu z)\Big]+\frac{\alpha}{(1+z)^3}\right\rbrace, \label{eq:density_transfer_model}
\end{equation}
where now $z^*$ is substituted by $\mu$, i.e. $z^*\to\mu$. From Fig. \ref{fig:sudden_transfer_model} it is possible to observe the difference in the evolution of Eq. \eqref{eq:density_transfer_model}, maintaining $\mu$ fixed and varying $\alpha$, the case $\alpha=0$ coincide with the standard evolution of matter. Moreover, in Fig \ref{fig:sudden_transfer_model2} it is fixed $\alpha$ and $\mu$ varies. The standard model is also recovered when $\alpha=0$.

Therefore, the injection of energy related with $Q$ can be deduced from Eq. \eqref{eq:densitynonconserved}, assuming $p_{0dm}=0$, as

\begin{widetext}
\begin{eqnarray}
    &&\frac{2 \mu^3}{\alpha}\frac{Q_{GST}}{\rho_{0dm}}= -3 (1 + z) \mu {\rm PolyLog}[2, -e^{-2 z\mu}]-\frac{3}{2} {\rm PolyLog}[3, -e^{-2 z \mu}] +    \mu^2 [3 z^2 \mu + z^3 \mu + 3 z (2 + z) \ln(1 + e^{-2 z \mu}) +\nonumber\\&& 
     6\mu\ln(1+z)+3 \ln(\cosh(z \mu))- (1 + z)^3 \mu\tanh(z \mu)],
\end{eqnarray}
\end{widetext}
where PolyLog$[x,y]$ is the polylogarithm function. Today ($z=0$), according to the previous equation, we are observing an injected energy density that takes the form
\begin{equation}\label{eq:24}
    \rho_{inj}=-\frac{3H_0^2\alpha m_p^2}{32\pi\mu^3}\left(\frac{\pi^2\mu}{2}+\frac{9\zeta(3)}{4}\right)\Omega_{0dm}=-Q_{GST},
\end{equation}
where $8\pi\rho_{0dm}\equiv 3H_0^2m_p^2\Omega_{0dm}$, according to the standard definitions in cosmology.

With all of this, it is possible to construct the dimensionless Friedmann equation as
\begin{eqnarray}\label{eq_Friedmann}
    &&E(z)^2\equiv \left(\frac{H(z)}{H_0}\right)^2=\mathcal{E}(z)+\frac{2(1-\Omega_{0r}-\Omega_{0b})}{\alpha+2}(1+z)^3\nonumber\\&&\times\left\lbrace\frac{1}{2}[2-\alpha+\alpha\tanh(\mu z)]+\frac{\alpha}{(1+z)^3}\right\rbrace, \label{eq:FriedmannMod}
\end{eqnarray}
where 
\begin{equation}
    \mathcal{E}(z)=\Omega_{0r}(1+z)^4+\Omega_{0b}(1+z)^3
\end{equation}
being $\Omega_{0r}=\Omega_{0\gamma}+\Omega_{0\nu}$, containing photons and neutrinos, respectively and the Friedmann constraint has already been applied. From $E(z)$, we conclude that the theory contains an extra free parameter in comparison with the $\Lambda$CDM model. Additionally, notice that when $\alpha=0$, the standard cosmological model without a cosmological constant is recovered.

Notice that the temperature can also be newly established if we compare the $\rho_{inj}$ with the density in Eq. \eqref{eq:rho} ($\rho\equiv\rho_{inj}$) at $z=0$, but now under the unimodular gravity framework, obtaining
\begin{equation}
    T_{0GST}^3=\left\vert\frac{45H_0\alpha m_p^2}{8\pi^3g\mu^3}\left(\frac{\pi^2\mu}{2}+\frac{9\zeta(3)}{4}\right)\frac{1-\Omega_{0r}-\Omega_{0b}}{\alpha+2}\right\vert. \label{eq:temperatureSTM}
\end{equation}
This result clearly is connected with a theory beyond GR (unimodualr gravity) in contrast with Eq. \eqref{eq:temperature1}, where the result is dependent of $\Omega_{0\Lambda}$. In this case a sudden transfer model dictates the temperature value, having a dependence of $\alpha$ and $\mu$. 

\begin{figure}
    \includegraphics[width=\columnwidth]{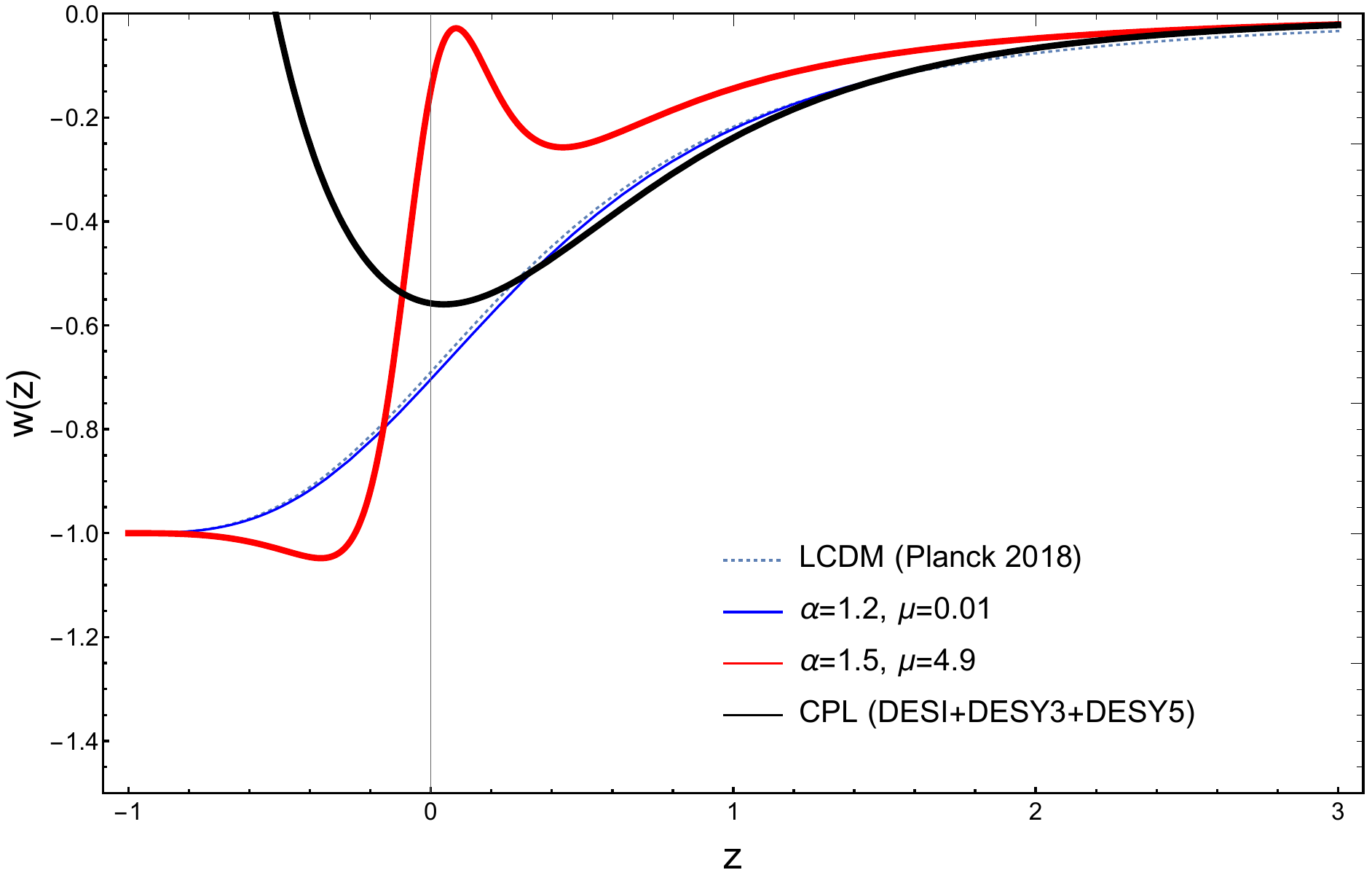}
    \caption{Reconstruction of the effective EoS using different values of $\alpha$ and $\mu$ and its comparison with $\Lambda$CDM and CPL. Notice how the model could fit to $\Lambda$CDM but also it is possible to have an universe with a deceleration phase.}
    \label{fig:EOS}
\end{figure}

Additionally, notice that the deceleration parameter can also be constructed in order to elucidate if Eq. \eqref{eq:FriedmannMod} presents an accelerated stage. The deceleration equation reads as
\begin{eqnarray}
    &&q(z)=\frac{(z+1)}{2E(z)^2}\Big\lbrace \mathcal{Q}(z)+\frac{1-\Omega_{0r}-\Omega_{0b}}{\alpha+2}(1+z)^2[6-3\alpha\nonumber\\&&+\alpha\mu(1+z){\rm sech}^2(\mu z)+3\alpha\tanh(\mu z)]\Big\rbrace-1,
\end{eqnarray}
where 
\begin{equation}
    \mathcal{Q}(z)\equiv3\Omega_{0b}(1+z)^2+4\Omega_{0r}(1+z)^3.
\end{equation}
Finally, notice that the effective equation of state (EoS) is given by the equation $3w(z)=2q(z)-1$. To illustrate how the effective EoS could behave in the final stages of the Universe's evolution, we plot it for different values of $\alpha$ and $\mu$, as shown in Figure \ref{fig:EOS}. Notice that, for certain values of the free parameters, the behavior fits very well the standard cosmological model; meanwhile, for large $\mu$, we observe oscillations that transition between quintessence, cosmological constant and a phantom field. The model is compared with $\Lambda$CDM and Chevalier-Polarski-Linder (CPL) \cite{Chevallier:2000qy,Linder:2003} parameterization in order to elucidate that under certain values it is possible to reproduce the standard cosmological model and through other parameters it is possible to obtain a decelerated phase similar to CPL but with remarked differences at $z\to-1$.
In this vein, the following sections is dedicated to explore through recent datasamples of cosmic chronometers, type Ia supernovae, hydrogen II galaxies and intermediate-luminosity quasars, which is the value of the free parameters and if prefers a $\Lambda$CDM or CPL tendency.  

\section{Data Sets and Constraints} \label{sec:constraints}

The parameter space of the model, $\boldsymbol{\Theta}=(h,\Omega_{0b}h^2,\alpha,\mu)$, is constrained using the following observational datasets:

\begin{itemize}
\item \textit{Cosmic Chronometers} (CC). We use a compilation of 33 measurements of the Hubble parameter, $H(z)$, covering the redshift interval $0.07<z<1.965$. The dataset consists of 18 statistically independent measurements and a subset of 15 correlated measurements \cite{M_Moresco_2012, Moresco_2015, Moresco_2016, Moresco_2020, Jiao_2023, Tomasetti_2023}. Accordingly, the CC contribution to the total likelihood is constructed by treating both subsets separately.

For the uncorrelated measurements, the chi-square statistic is given by
\begin{equation}
\chi^2_{\rm CC,uncorr} =
\sum_{i=1}^{18}
\frac{\left[H_{\rm obs}(z_i)-H_{\rm th}(z_i,\boldsymbol{\Theta})\right]^2}
{\sigma_i^2},
\end{equation}
where $H_{\rm obs}(z_i)$ and $H_{\rm th}(z_i,\boldsymbol{\Theta})$ represent the observed and theoretical Hubble parameter values, respectively, and $\sigma_i$ denotes the corresponding observational uncertainty.

On the other hand, the correlated measurements are incorporated through their full covariance matrix. The corresponding chi-square contribution reads
\begin{equation}
\chi^2_{\rm CC,corr} =
\Delta\mathbf{H}^{\,T}\mathbf{C}^{-1}\Delta\mathbf{H},
\end{equation}
where $\Delta\mathbf{H}$ is the residual vector between the observed and theoretical predictions, with components
\begin{equation}
\Delta H_i =
H_{\rm obs}(z_i)-H_{\rm th}(z_i,\boldsymbol{\Theta}),
\end{equation}
and $\mathbf{C}$ denotes the covariance matrix of the correlated measurements.

The total CC contribution to the likelihood is then obtained by combining both subsets:
\begin{equation}
\chi^2_{\rm CC} =
\chi^2_{\rm CC,uncorr}+\chi^2_{\rm CC,corr}.
\end{equation}

 \item \textit{Type Ia Supernovae} (SNIa). We incorporate the Pantheon+ compilation \cite{Scolnic2018-qf, Brout_2022}, consisting of 1701 distance modulus measurements over the redshift interval $0.001<z<2.26$. The observational uncertainties include both statistical and systematic contributions, which are accounted for through the full covariance matrix, ensuring a consistent treatment of the correlations among the supernova measurements.

The theoretical prediction for the distance modulus is expressed as
\begin{equation}
\mu_{\rm th}(z,\boldsymbol{\Theta};\mathcal{M})
=
5\log_{10}\left[\frac{d_L(z,\boldsymbol{\Theta})}{\mathrm{Mpc}}\right]
+25+\mathcal{M},
\end{equation}
where $\mathcal{M}$ is a nuisance parameter that incorporates the dependence on the absolute magnitude calibration. For a spatially flat cosmological background, the luminosity distance is calculated from the expansion history according to
\begin{equation}
d_L(z,\boldsymbol{\Theta})
=
(1+z)\int_0^z
\frac{d\tilde{z}}{H(\tilde{z},\boldsymbol{\Theta})}.
\end{equation}
Rather than treating $\mathcal{M}$ as an additional free parameter in the MCMC sampling, we analytically marginalize over this nuisance parameter following the prescription of \cite{Conley2010}. This procedure yields an effective chi-square statistic that depends only on the cosmological parameters:
\begin{equation}
\chi^2_{\rm SNIa}
=
a-\frac{b^2}{e}
+\ln\left(\frac{e}{2\pi}\right),
\end{equation}
where the quantities entering this expression are defined as
\begin{align}
a &= \mathbf{X}^{T}\mathbf{C}^{-1}\mathbf{X},\\
b &= \mathbf{X}^{T}\mathbf{C}^{-1}\mathbf{1},\\
e &= \mathbf{1}^{T}\mathbf{C}^{-1}\mathbf{1}.
\end{align}
Here, $\mathbf{C}$ represents the full Pantheon+ covariance matrix, $\mathbf{1}$ is a vector whose components are all equal to unity, and $\mathbf{X}$ denotes the residual vector evaluated at $\mathcal{M}=0$:
\begin{equation}
X_i =
\mu_{\rm obs}(z_i)-
\mu_{\rm th}(z_i,\boldsymbol{\Theta};\mathcal{M}=0),
\end{equation}
with $\mu_{\rm obs}$ and $\mu_{\rm th}$ denoting the observed and theoretical distance moduli, respectively. This marginalization effectively removes the dependence on the absolute magnitude calibration, allowing the cosmological parameters to be constrained independently of $\mathcal{M}$.

\item \textit{Hydrogen II galaxies} (HIIG). The HIIG sample provides an independent cosmological probe through the empirical correlation between the H$\beta$ luminosity and the velocity dispersion of the ionized gas in compact, actively star-forming galaxies. This relation allows their intrinsic luminosities to be estimated and, consequently, their distances to be inferred. We adopt a compilation of 181 distance-modulus measurements spanning the redshift interval $0.01<z<2.6$ \cite{GonzalezMoran2019,Gonzalez-Moran:2021drc}.

The comparison between the observational data and the theoretical predictions is performed by means of the standard chi-square statistic,
\begin{equation}
\chi^2_{\rm HIIG} =
\sum_{i=1}^{181}
\frac{\left[\mu_{\rm obs}(z_i)
-\mu_{\rm th}(z_i;\boldsymbol{\Theta})\right]^2}
{\sigma_i^2},
\label{eq}
\end{equation}
where $\mu_{\rm obs}(z_i)$ and $\mu_{\rm th}(z_i;\boldsymbol{\Theta})$ denote the observed and theoretical distance moduli, respectively, while $\sigma_i$ represents the corresponding observational uncertainty. The latter accounts for the propagated uncertainties associated with the H$\beta$ luminosity--velocity dispersion relation, as well as the observational errors in the H$\beta$ flux and velocity dispersion.

\item \textit{Intermediate-luminosity quasars} (QSO). QSO provide an additional cosmological probe through their use as standard rulers. In particular, compact radio sources associated with active galactic nuclei exhibit an approximately constant intrinsic linear size, which allows their angular-size measurements to be related to the angular diameter distance. Following the compilation presented in \cite{ShuoQSO:2017}, we consider a sample of 120 intermediate-luminosity quasars observed through very-long-baseline interferometry (VLBI), covering the redshift interval $0.46<z<2.76$. These sources exhibit negligible dependence of their intrinsic linear size on redshift and luminosity, making them suitable candidates for cosmological standard rulers.

The theoretical angular size of a compact radio source is expressed as
\begin{equation}
    \theta_{\rm th}(z,\boldsymbol{\Theta})
    =
    \frac{l_m}{D_A(z,\boldsymbol{\Theta})},
\end{equation}
where $l_m$ denotes the characteristic intrinsic linear size of the compact structure and $D_A(z,\boldsymbol{\Theta})$ is the angular diameter distance predicted by the cosmological model. For a spatially flat Universe, the latter is given by
\begin{equation}
    D_A(z,\boldsymbol{\Theta})
    =
    \frac{1}{1+z}
    \int_0^z \frac{d\tilde{z}}
    {H(\tilde{z},\boldsymbol{\Theta})}.
\end{equation}
The observational constraints are obtained by comparing the predicted angular sizes with the corresponding measurements. Assuming independent observational uncertainties, the chi-square statistic is constructed as
\begin{equation}
    \chi^2_{\rm QSO}
    =
    \sum_{i=1}^{120}
    \left[
    \frac{
    \theta_{\rm th}(z_i,\boldsymbol{\Theta})
    -\theta_i^{\rm obs}
    }{\sigma_{\theta_i}}
    \right]^2,
    \label{eq:chi2_qso}
\end{equation}
where $\theta_i^{\rm obs}$ and $\sigma_{\theta_i}$ represent the observed angular size and its corresponding uncertainty for the $i$-th quasar, respectively. The intrinsic linear size of the compact radio sources has been calibrated independently of the cosmological model, yielding $l_m=11.03\pm0.25$ pc \cite{ShuoQSO:2017}. This calibration allows the quasar sample to be incorporated into the cosmological analysis as an independent constraint on the expansion history of the Universe.

\end{itemize}

The cosmological parameters are constrained through a Bayesian analysis based on Markov Chain Monte Carlo (MCMC) sampling. We adopt uniform prior distributions within the following intervals:
\begin{equation}
\begin{aligned}
h &\in [0.3,0.8],\
\Omega_{0b}&\in [0,0.5],\
\alpha &\in [0.1,3],\
\mu &\in [0,2].
\end{aligned}
\end{equation}
The posterior probability distributions are explored using the \texttt{emcee} Python package. Convergence is assessed through the integrated autocorrelation time of the chains. Accordingly, we perform 4000 MCMC steps for each of the 300 walkers to ensure adequate sampling of the parameter space.

Assuming statistical independence among the observational datasets, the joint likelihood is constructed as the product of the individual likelihoods. Equivalently, the corresponding total chi-square statistic is given by
\begin{equation}\label{eq}
-2\ln\mathcal{L}_{\rm total}
\equiv \chi^2_{\rm total}
= \sum_i \chi_i^2,
\end{equation}
where the sum runs over the individual chi-square contributions from the CC, SNIa, HIIG, and QSO datasets.
Finally, we conduct a second Bayesian analysis by adopting Gaussian priors on $h = 0.6766 \pm 0.0042$ and $\Omega_{0b}h^2 = 0.02202 \pm 0.00046$, as reported in Ref.~\cite{Planck:2018}.

\subsection{Cosmological Results}

 We start extending the idea to a theory compatible with constant particle emission; in this case, unimodular gravity. In the simplest case compatible with UG, the sudden transfer model, the energy emission also occurs at the MeV scale. In both cases, we deal with dark energy that behaves as a cosmological constant. Hereafter, we extend ST model, now dubbed as a generalized sudden transfer model. We generalize it by applying a hyperbolic function that converts a cosmological constant into dynamical dark energy. To obtain the energy emission in this case, we study it in the $z=0$ region. Thus, we need to determine the free parameters by constraining them with data samples.

\begin{figure*}
   \centering
   \includegraphics[width=0.6\textwidth]{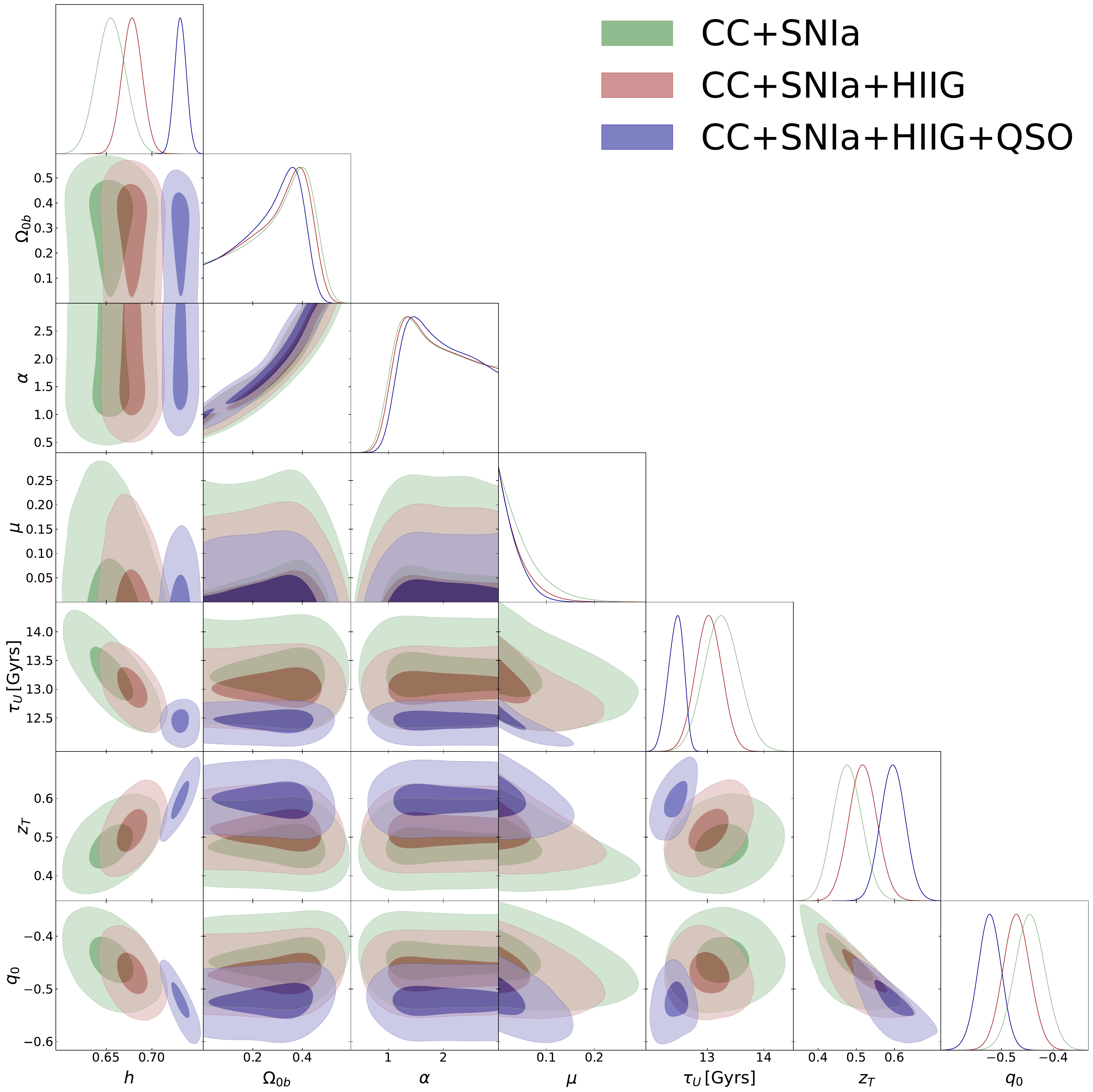}
   \caption{Posterior distributions for the GSTM parameters $\boldsymbol{\Theta }= (h, \Omega_{0b}, \alpha, \mu)$ obtained from the MCMC analysis considering Uniform priors on $h$ and $\Omega_{0b}h^2$. Diagonal panels show the marginalized 1D posteriors, while off-diagonal panels display the joint 2D regions at $1\sigma$ and $2\sigma$ confidence levels.}
   \label{fig:contours}
\end{figure*}

\begin{figure*}
   \centering
   \includegraphics[width=0.6\textwidth]{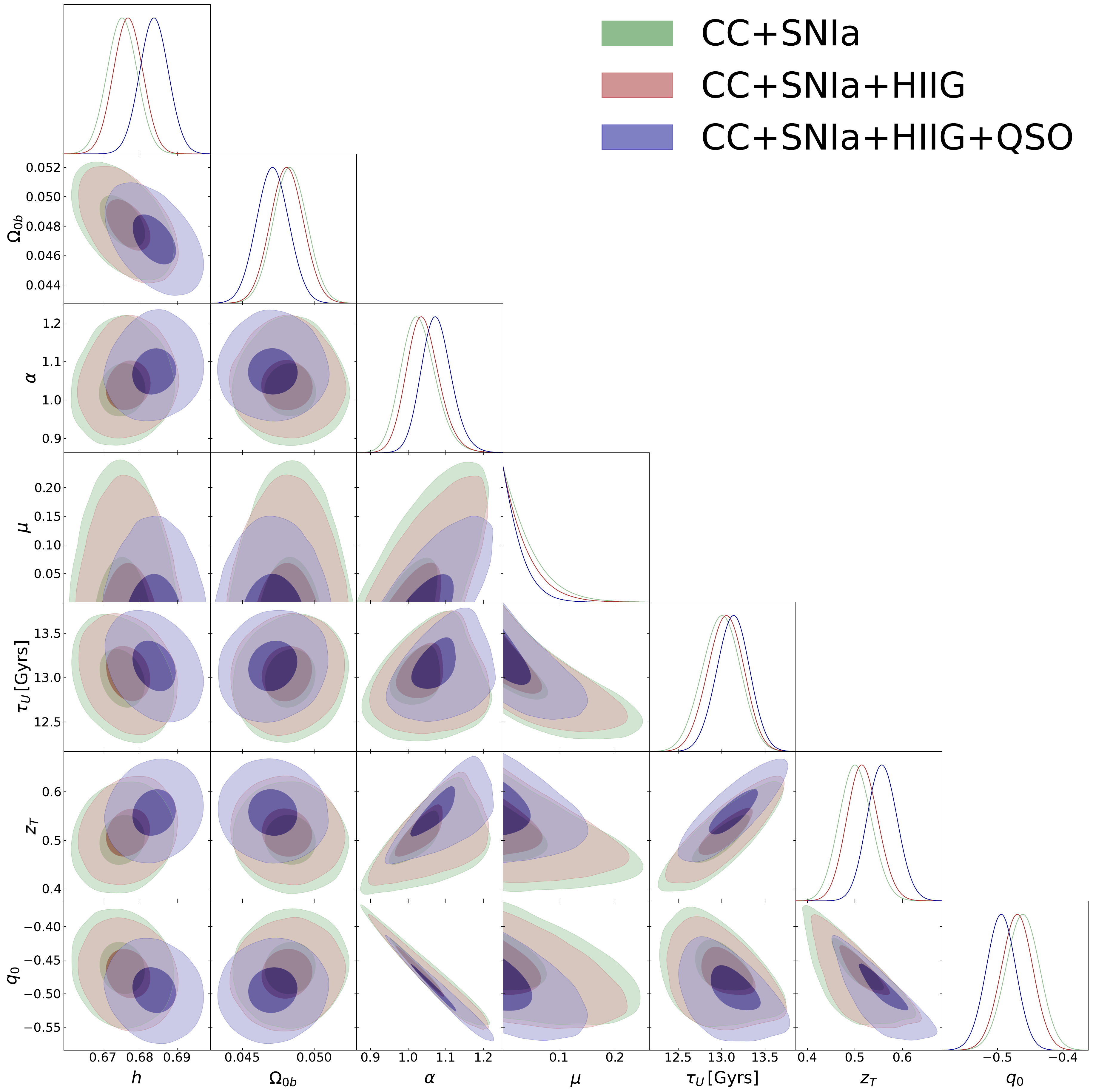}
   \caption{Posterior distributions for the GSTM parameters $\boldsymbol{\Theta }= (h, \Omega_{0b}, \alpha, \mu)$ obtained from the MCMC analysis considering Gaussian priors on $h$ and $\Omega_{0b}h^2$. Diagonal panels show the marginalized 1D posteriors, while off-diagonal panels display the joint 2D regions at $1\sigma$ and $2\sigma$ confidence levels.}
   \label{fig:contours_gaussprior}
\end{figure*}

\begin{figure*}
   \centering
   \includegraphics[width=0.3\textwidth]{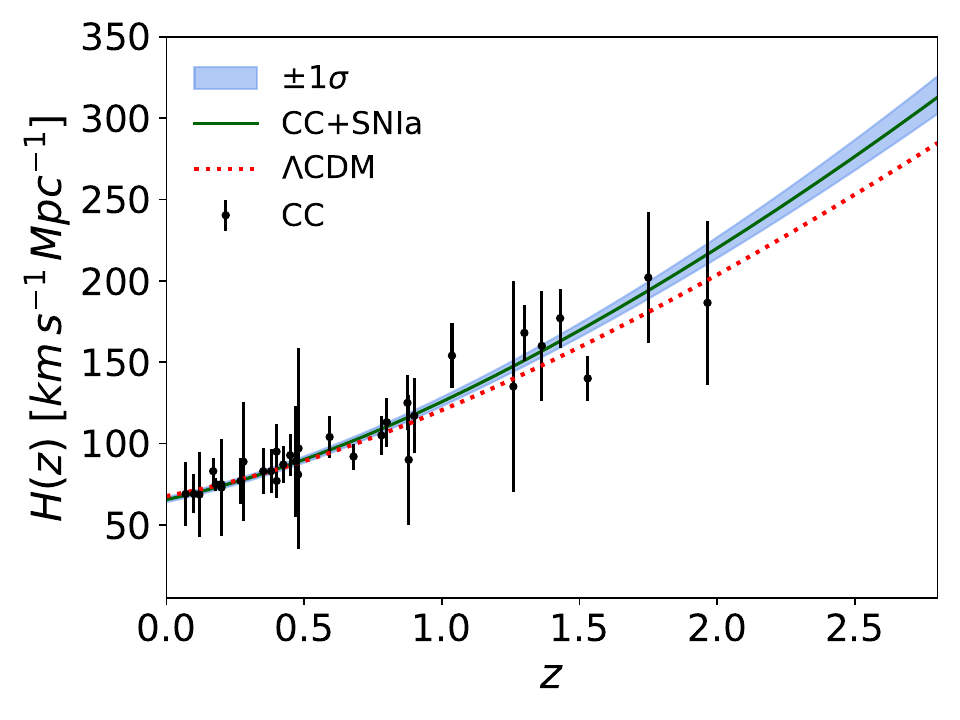}
   \includegraphics[width=0.3\textwidth]{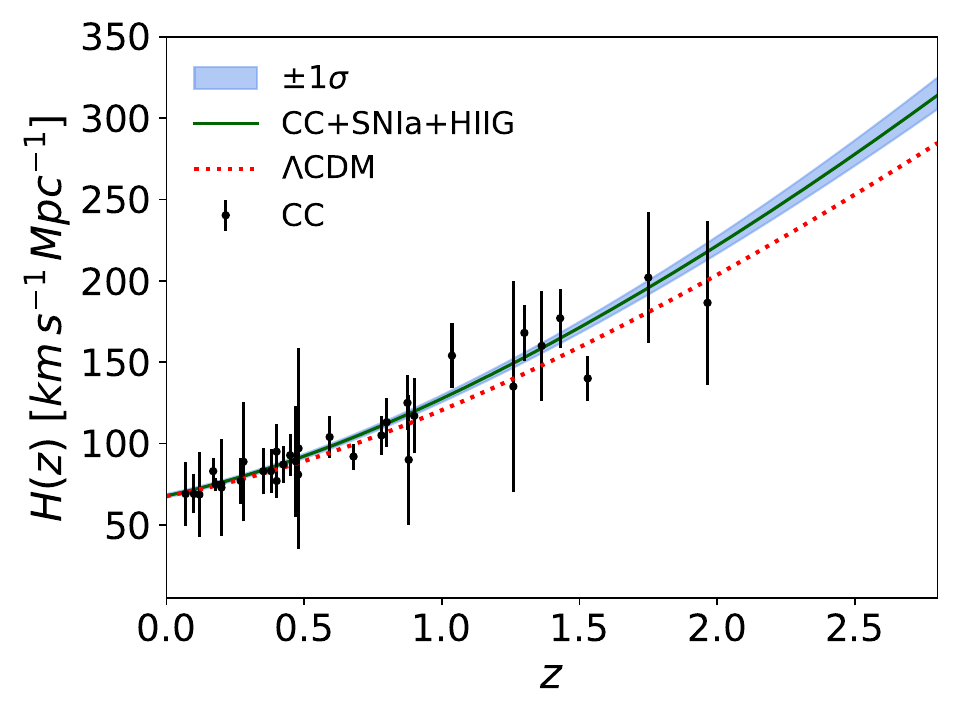}
   \includegraphics[width=0.3\textwidth]{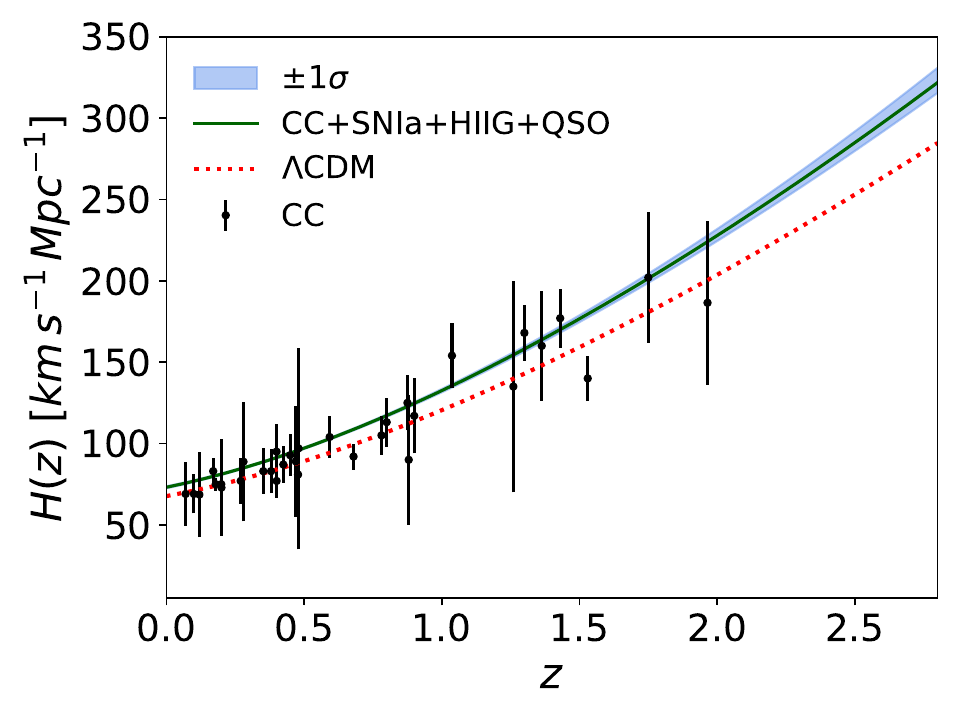}
   \\
   \includegraphics[width=0.3\textwidth]{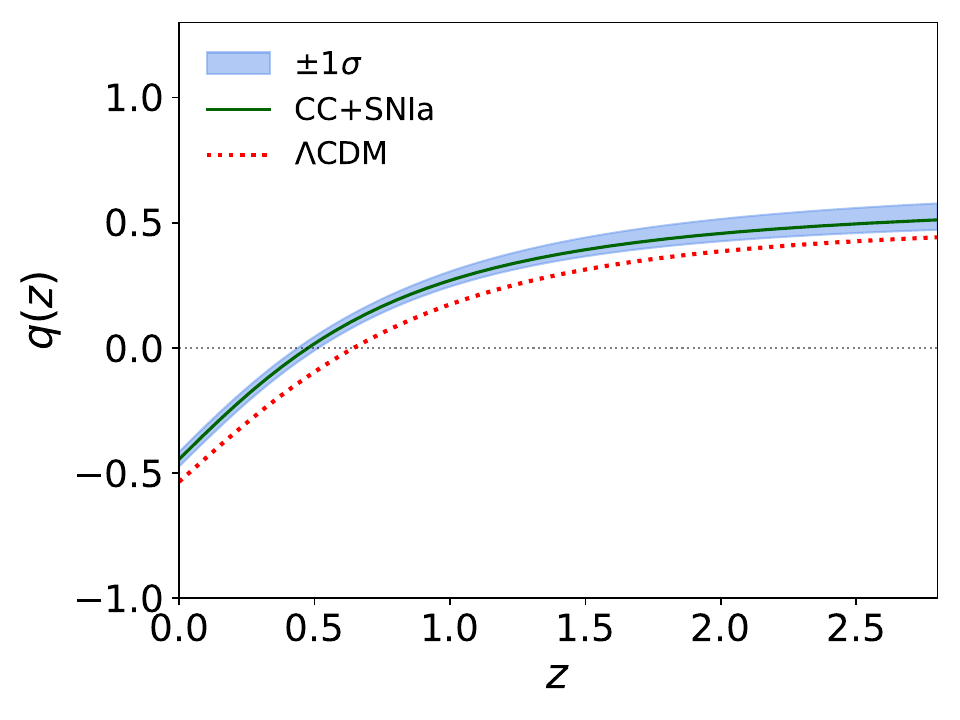}
   \includegraphics[width=0.3\textwidth]{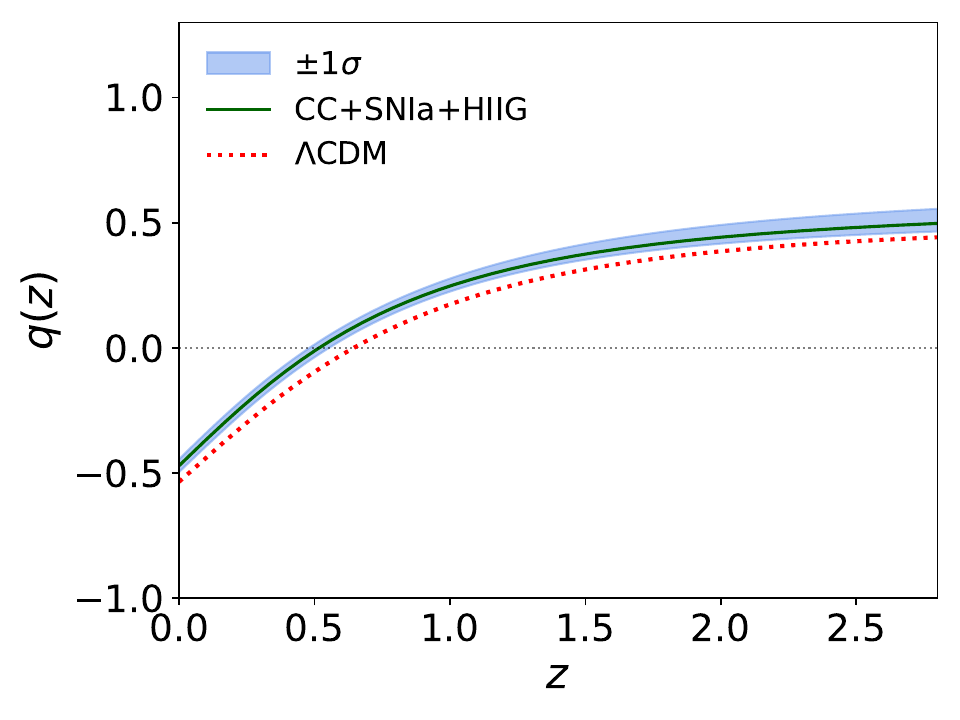}
   \includegraphics[width=0.3\textwidth]{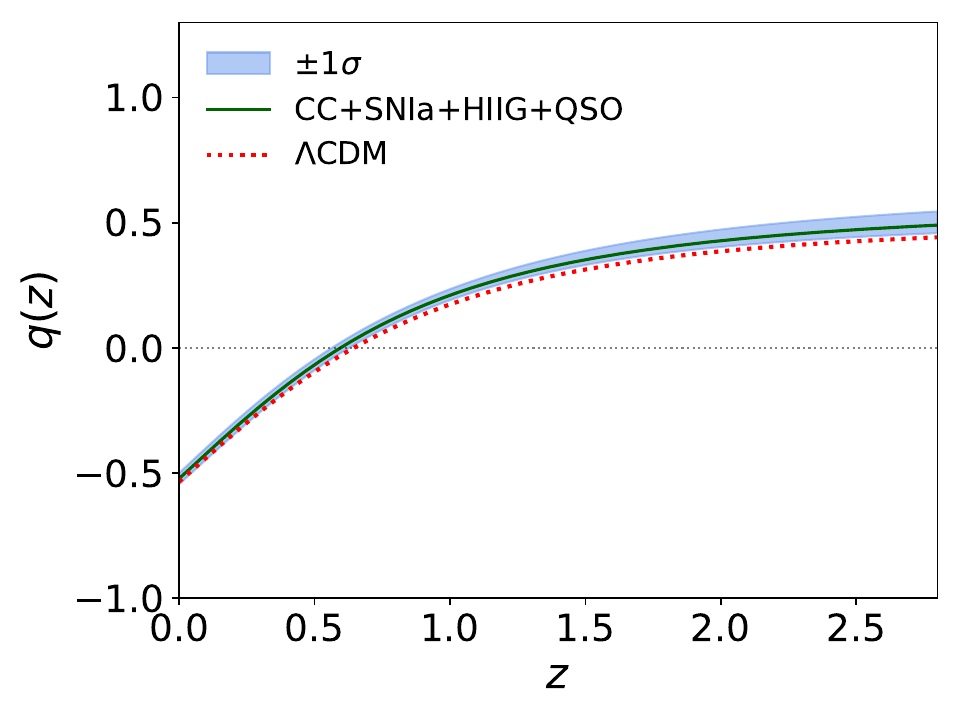}
   \\
   \includegraphics[width=0.3\textwidth]{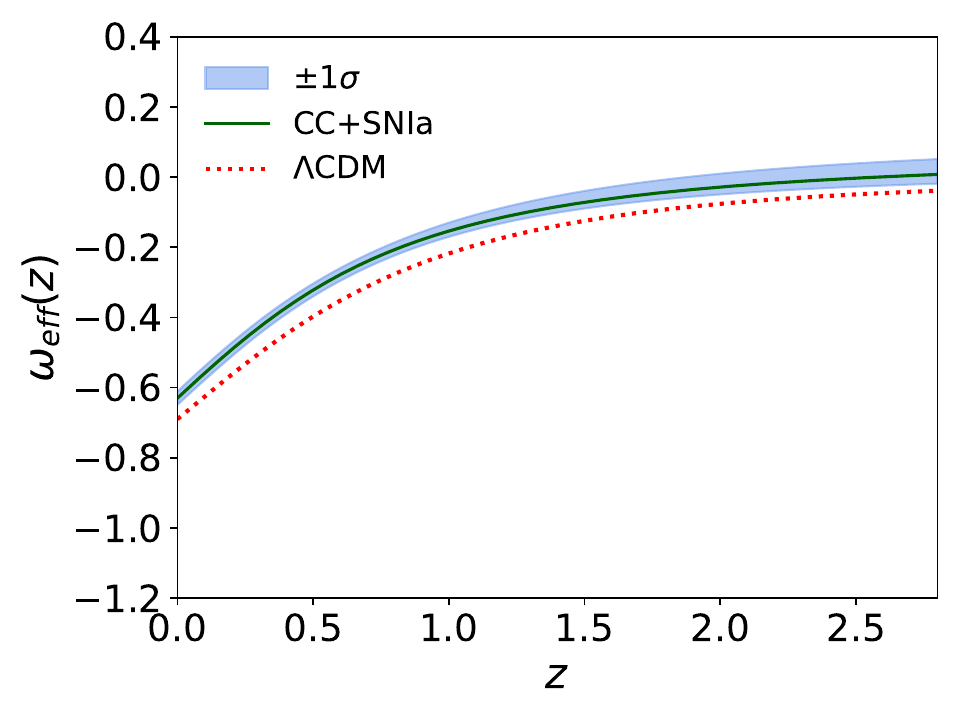}
   \includegraphics[width=0.3\textwidth]{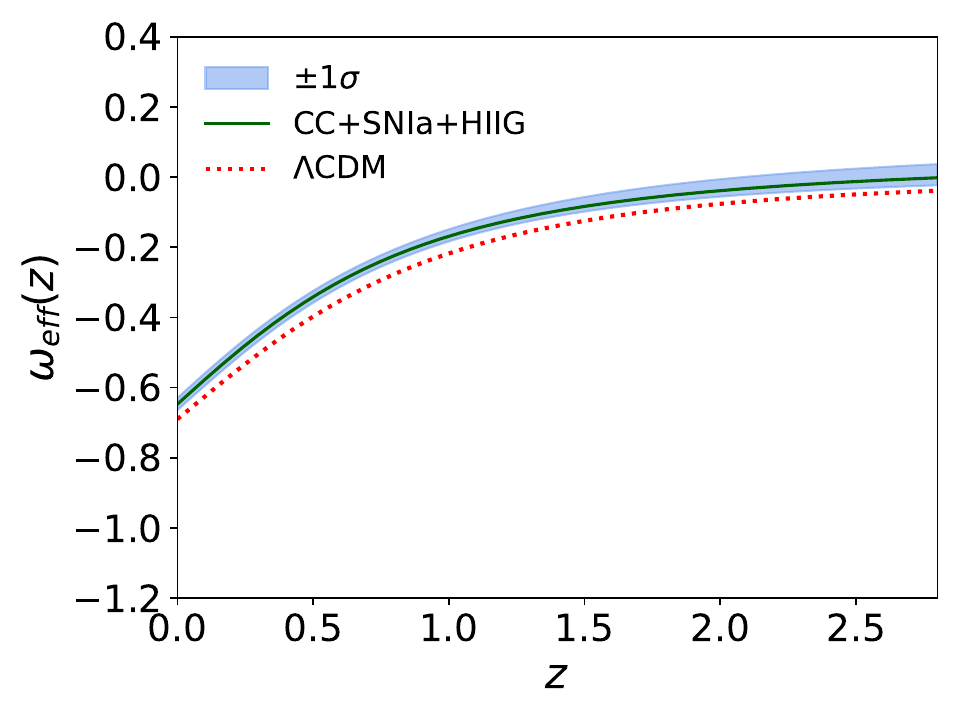}
   \includegraphics[width=0.3\textwidth]{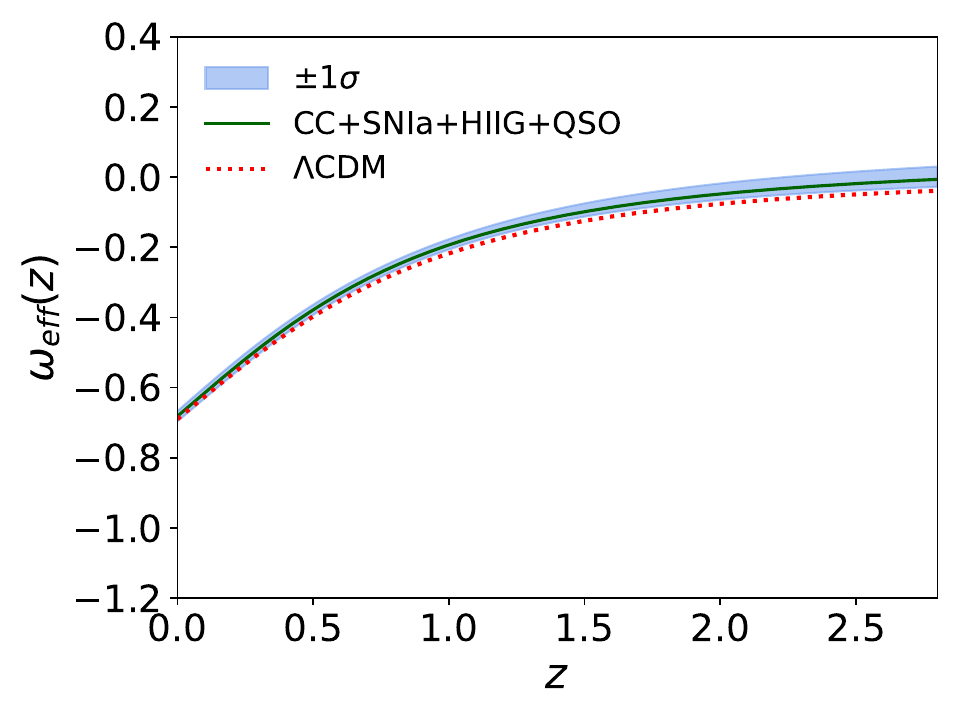}
   \caption{Reconstructions of the expansion history for our model parametrization  using three data combinations (left to right): CC+SNIa, CC+SNIa+HIIG and CC+SNIa+HIIG+QSO and Uniform priors on $h$ and $\Omega_bh^2$. From top to bottom, we show the Hubble parameter $H(z)$, the deceleration parameter $q(z)$, and the effective equation of state $w_{\rm eff}(z)$. Solid curves correspond to the posterior median reconstruction, with shaded regions indicating the $1\sigma$  intervals. The reference $\Lambda$CDM prediction is overplotted as a red dashed curve.}
   \label{fig:cosmography}
\end{figure*}

\begin{figure*}
   \centering
   \includegraphics[width=0.3\textwidth]{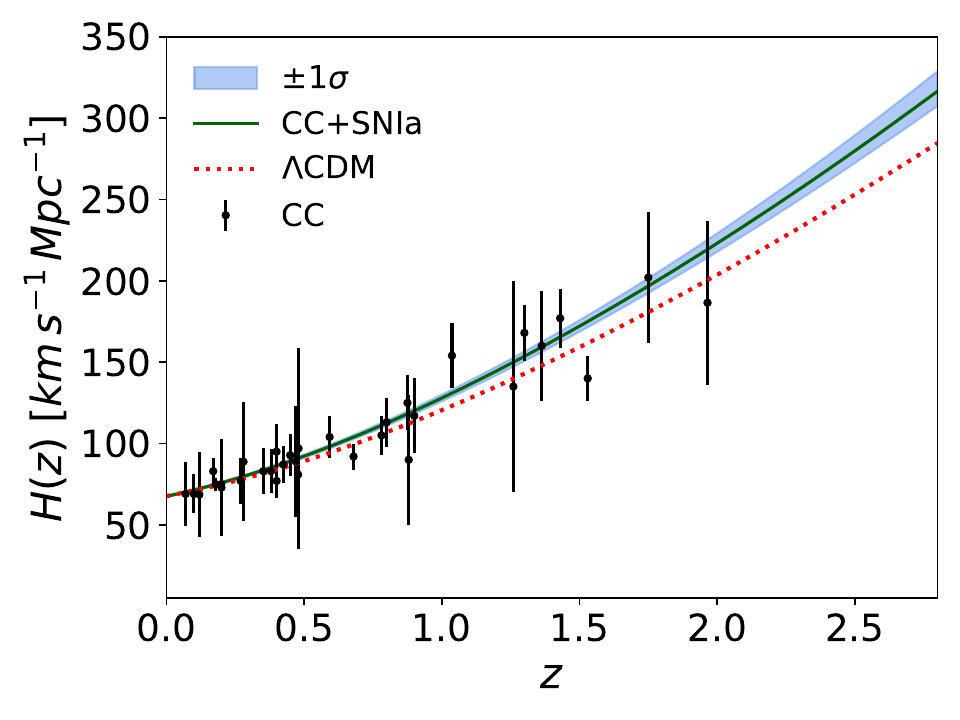}
   \includegraphics[width=0.3\textwidth]{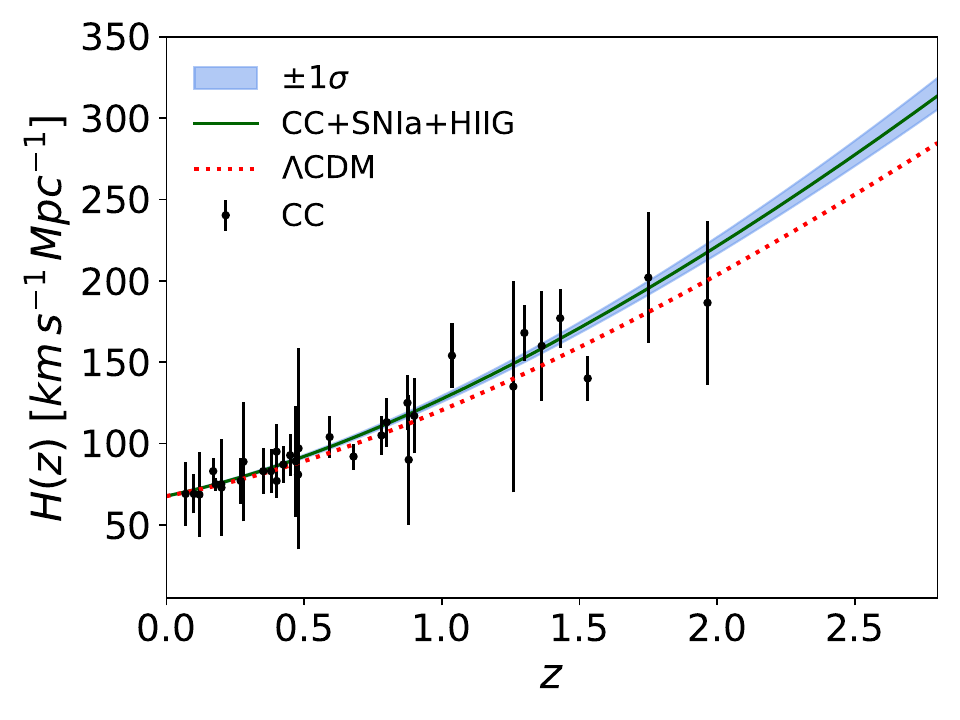}
   \includegraphics[width=0.3\textwidth]{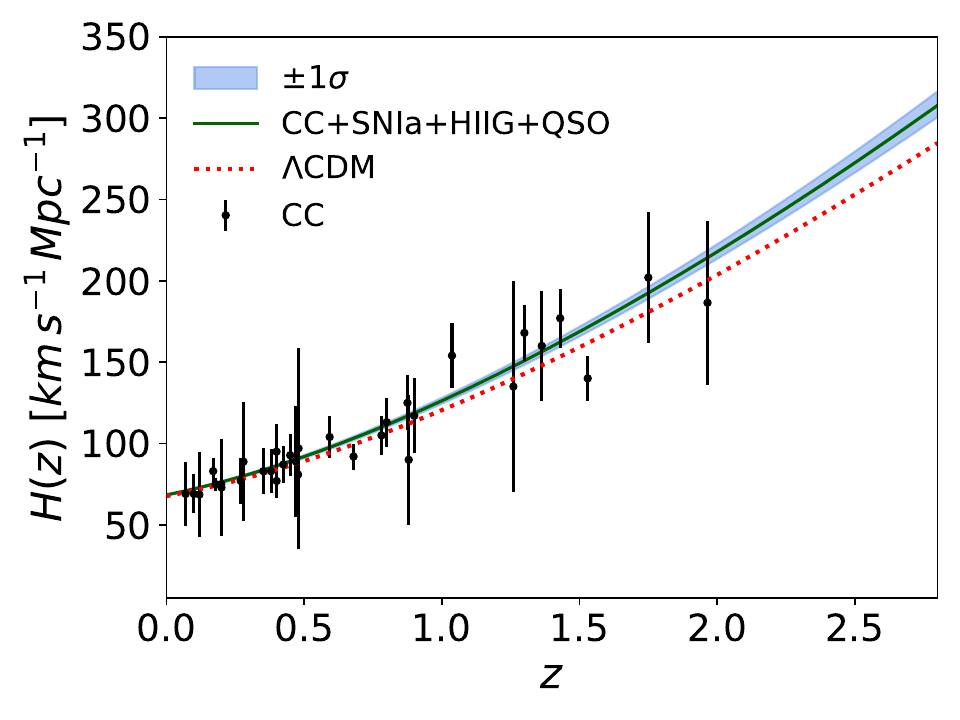}
   \\
   \includegraphics[width=0.3\textwidth]{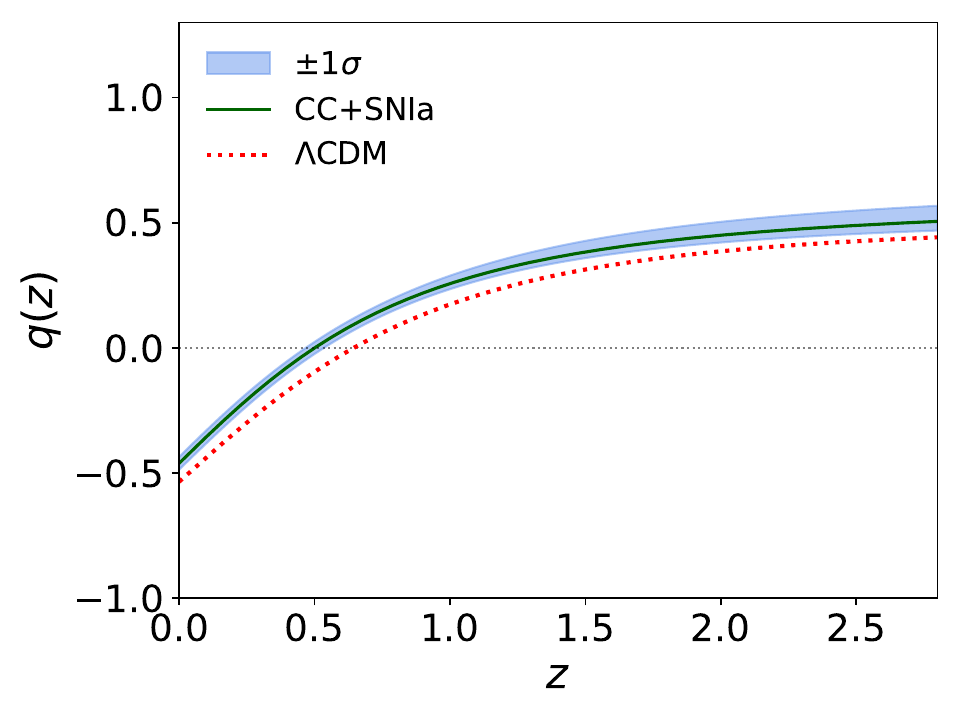}
   \includegraphics[width=0.3\textwidth]{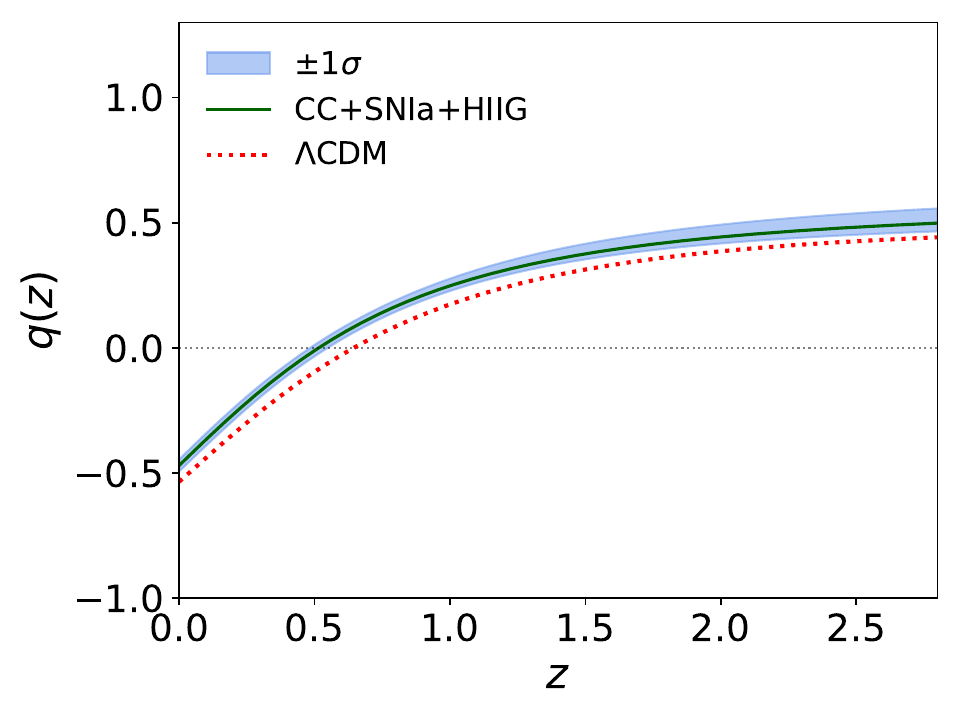}
   \includegraphics[width=0.3\textwidth]{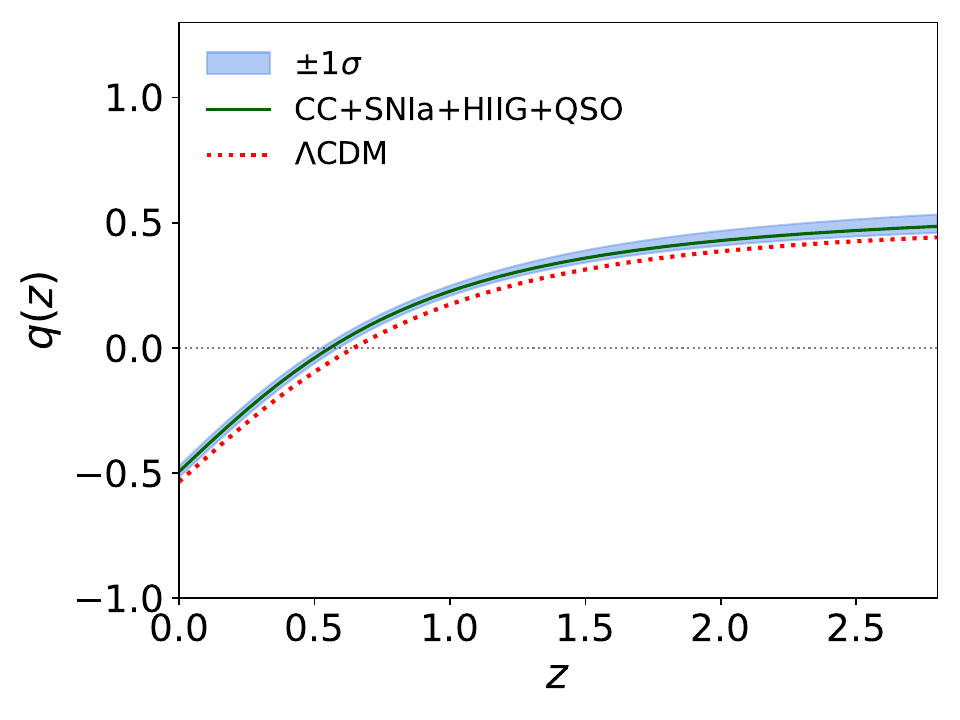}\\
   \includegraphics[width=0.3\textwidth]{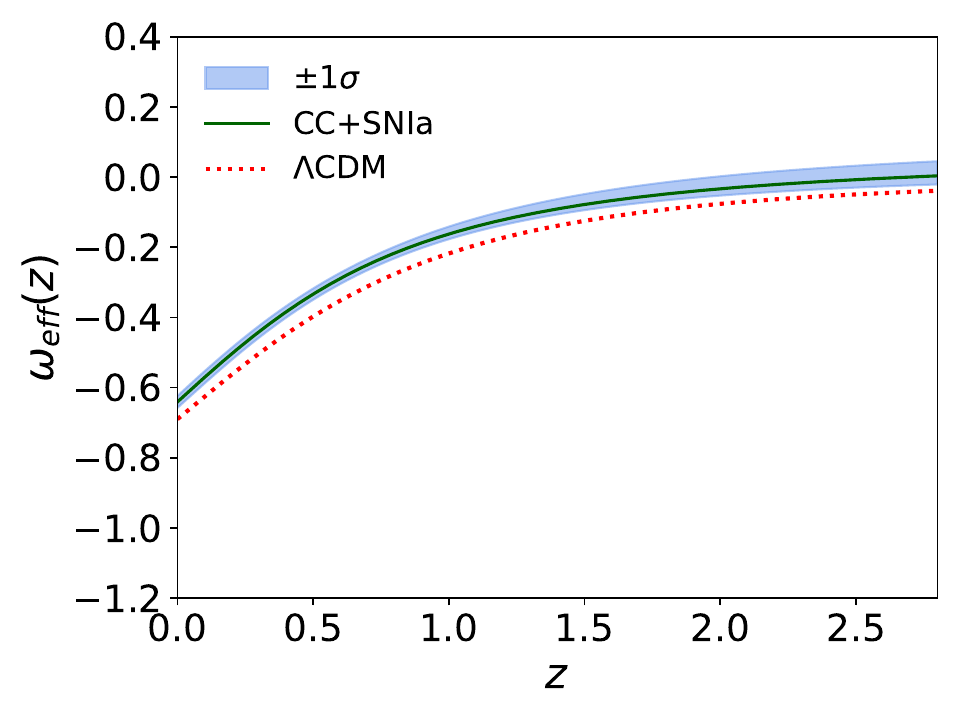}
   \includegraphics[width=0.3\textwidth]{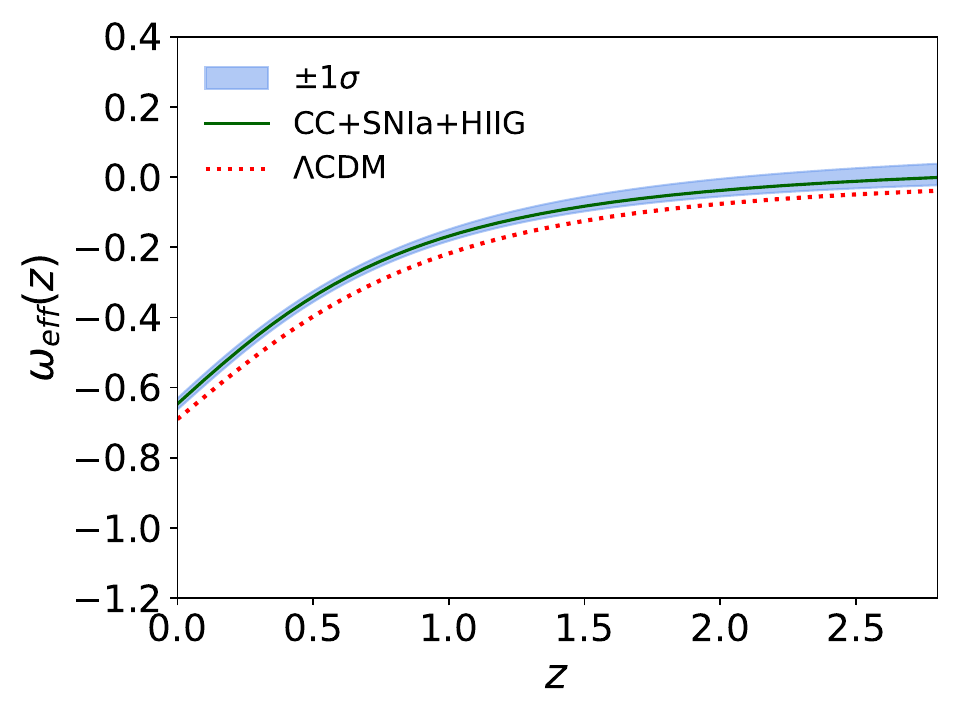}
   \includegraphics[width=0.3\textwidth]{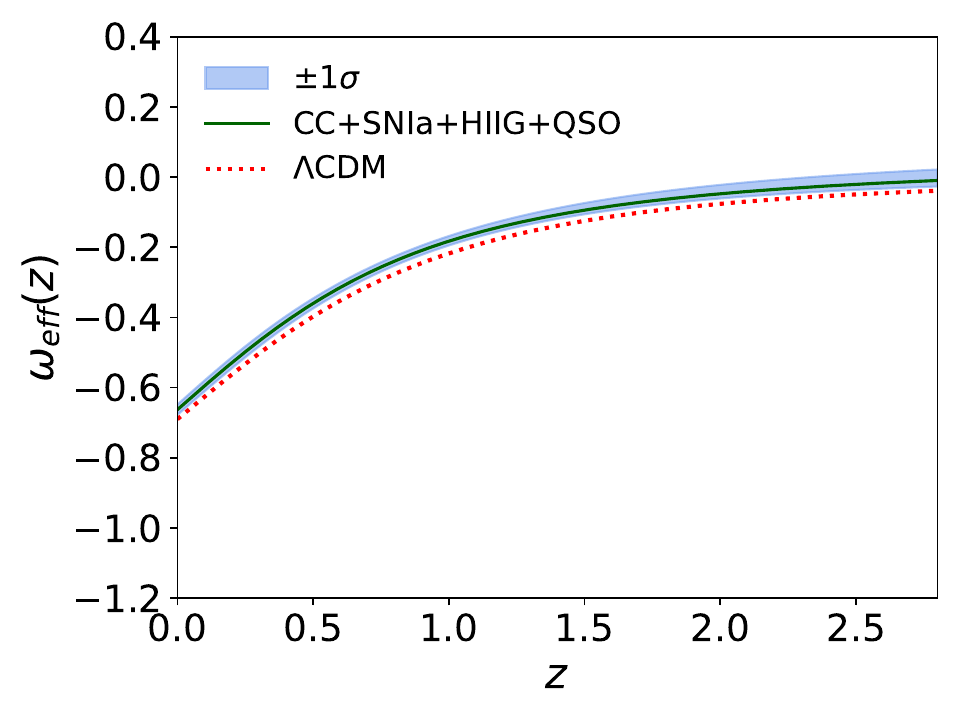}
   \caption{Reconstructions of the expansion history for our model parametrization  using three data combinations (left to right): CC+SNIa, CC+SNIa+HIIG and CC+SNIa+HIIG+QSO and Gaussian priors on $h$ and $\Omega_bh^2$. From top to bottom, we show the Hubble parameter $H(z)$, the deceleration parameter $q(z)$, and the effective equation of state $w_{\rm eff}(z)$. Solid curves correspond to the posterior median reconstruction, with shaded regions indicating the $1\sigma$  intervals. The reference $\Lambda$CDM prediction is overplotted as a red dashed curve.}
   \label{fig:cosmography_gaussprior}
\end{figure*}

Therefore, we implement constraints using cosmic chronometers, type Ia supernovae, hydrogen II galaxies, and intermediate-luminosity quasar data samples, with results shown in Figs. \ref{fig:contours} (uniform priors) and \ref{fig:contours_gaussprior} (Gaussian priors) together with Table \ref{tab:bf_model}. Notice that the parameters are: $\alpha=1.88$ ($\alpha=1.07$) for the joint analysis and $\mu=0.02$ ($0.02$), showing a soft transition due to the $\tanh(x)$ function. From the reconstruction of $H(z)$ and $q(z)$ presented in Figs. \ref{fig:cosmography} and \ref{fig:cosmography_gaussprior}, we observe that the evolution is consistent with the standard cosmological model at low redshifts; however, as $z$ increases, the difference becomes remarkable. Note that the behavior of $q(z)$ in both cases (uniform and Gaussian) is compatible with the standard model, but with subtle differences. The evolution of $H(z)$ and $q(z)$, and their differences from the $\Lambda$CDM model, affect the Universe's age. In the uniform case, the age is lower than expected because the dimensionless Hubble constant is $h=0.73$; in the Gaussian case, the age increases and matches $\Lambda$CDM. This increase happens because now $h=0.68$.

With all these previous results, we finally obtain the temperature associated with the particles in the GSTM case. Table \ref{tab:temperature} summarizes our results, using the median values for the joint in Table \ref{tab:bf_model}. Note that the energies are now at $2.76$ GeV (uniform) and $3.07$ GeV (Gaussian), respectively, which differ from the MeV case. This result shows that dynamical dark energy should emit in the GeV region, whereas constant dark energy emits in the MeV region. 

\begin{table*}[ht!]
	\centering
	\caption{Median values and their $1\sigma$ confidence interval.}
	\label{tab:bf_model}
	\begin{tabular}{lcccccccc} 
    \hline
 Data & $\chi^2$ & $h$ & $\Omega_{0b}$ & $\alpha$ & $\mu$ & $\tau_U$ (Gyrs) & $z_T$ & $q_0$ \\ [0.9ex]
    \hline
    \multicolumn{9}{c}{Uniform priors on $h$ and $\Omega_bh^2$} \\ [0.9ex]
CC+SNIa          &2021.36 & $0.655^{+0.016}_{-0.016}$  & $0.329^{+0.107}_{-0.190}$  & $1.804^{+0.781}_{-0.631}$  & $0.037^{+0.053}_{-0.027}$  & $13.255^{+0.316}_{-0.302}$  & $0.476^{+0.038}_{-0.037}$  & $-0.445^{+0.029}_{-0.029}$  \\ [0.9ex] 
CC+SNIa+HIIG     &2465.64 & $0.678^{+0.011}_{-0.011}$  & $0.317^{+0.105}_{-0.181}$  & $1.827^{+0.765}_{-0.617}$  & $0.027^{+0.041}_{-0.020}$  & $13.024^{+0.233}_{-0.230}$  & $0.517^{+0.037}_{-0.036}$  & $-0.471^{+0.026}_{-0.026}$  \\ [0.9ex] 
CC+SNIa+HIIG+QSO &5621.34 & $0.731^{+0.006}_{-0.006}$  & $0.293^{+0.100}_{-0.165}$  & $1.883^{+0.717}_{-0.585}$  & $0.023^{+0.032}_{-0.017}$  & $12.451^{+0.126}_{-0.149}$  & $0.596^{+0.032}_{-0.032}$  & $-0.523^{+0.022}_{-0.023}$  \\ [0.9ex] 
\hline
\multicolumn{9}{c}{Gaussian priors on $h$ and $\Omega_bh^2$} \\ [0.9ex]
CC+SNIa &2022.72 & $0.675^{+0.004}_{-0.004}$  & $0.048^{+0.001}_{-0.001}$  & $1.026^{+0.047}_{-0.043}$  & $0.032^{+0.046}_{-0.024}$  & $12.996^{+0.213}_{-0.222}$  & $0.501^{+0.034}_{-0.033}$  & $-0.461^{+0.025}_{-0.026}$  \\ [0.9ex] 
CC+SNIa+HIIG &2465.70 & $0.677^{+0.004}_{-0.004}$  & $0.048^{+0.001}_{-0.001}$  & $1.038^{+0.044}_{-0.040}$  & $0.028^{+0.041}_{-0.021}$  & $13.048^{+0.202}_{-0.208}$  & $0.516^{+0.033}_{-0.032}$  & $-0.470^{+0.024}_{-0.024}$  \\ [0.9ex] 
CC+SNIa+HIIG+QSO &5640.26 & $0.684^{+0.004}_{-0.004}$  & $0.047^{+0.001}_{-0.001}$  & $1.074^{+0.041}_{-0.038}$  & $0.020^{+0.029}_{-0.015}$  & $13.133^{+0.185}_{-0.190}$  & $0.557^{+0.032}_{-0.031}$  & $-0.495^{+0.022}_{-0.022}$  \\ [0.9ex] 
\hline
	\end{tabular}
\end{table*}

\begin{table*}[ht!]
	\centering
	\caption{Temperature obtained from the median values of Table \ref{tab:bf_model} together with equation \eqref{eq:temperatureSTM} at $z=0$, assuming the GST model.}
	\label{tab:temperature}
	\begin{tabular}{lcc} 
    \hline
 Data & $g=2$ & $g=1$ \\ [0.9ex]
    \hline
    \multicolumn{3}{c}{Uniform priors on $h$ and $\Omega_bh^2$} \\ [0.9ex]
CC+SNIa          & $\sim1.290$GeV & $\sim1.625$GeV\\ [0.9ex] 
CC+SNIa+HIIG     &  $\sim1.793$GeV & $\sim2.259$GeV\\ [0.9ex] 
CC+SNIa+HIIG+QSO & $\sim2.189$GeV & $\sim2.759$GeV\\ [0.9ex] 
\hline
\multicolumn{3}{c}{Gaussian priors on $h$ and $\Omega_bh^2$} \\ [0.9ex]
CC+SNIa & $\sim1.510$GeV & $\sim1.902$GeV\\ [0.9ex] 
CC+SNIa+HIIG &  $\sim1.727$GeV & $\sim2.177$GeV \\ [0.9ex] 
CC+SNIa+HIIG+QSO & $\sim2.435$GeV & $\sim3.067$GeV\\ [0.9ex] 
\hline
	\end{tabular}
\end{table*}

\section{Astrophysical Implications}\label{sec:Astrophysics}

The cosmological analysis presented in the previous sections provides characteristic energy scales associated with the effective bosonic sector. However, the microscopic origin of the particle-production mechanism remains an open question. Motivated by the connection between microscopic particle production and cosmological energy injection established in Eqs.~\eqref{eq:gamma} and \eqref{eq:Q}, we explore Hawking evaporation of primordial black holes (PBHs) as a possible astrophysical realization of such a mechanism. Using the energy scales inferred from the GSTM, we estimate the characteristic properties of a monochromatic PBH population and investigate the conditions under which its associated particle-production rate could be comparable to that inferred from the cosmological diffusion term. We further discuss the astrophysical implications of this scenario and its potential to be tested against independent observations.

\subsection{Bosonic Particle Production from Primordial Black Holes}

For a monochromatic population of primordial black holes (PBHs), the instantaneous energy-emission rate per unit physical volume is
\begin{equation}\label{eq:PBH_rate}
\mathcal{Q}_{\rm PBH}(z)=
n_{\rm PBH}(z)L_{\rm PBH}(z),
\end{equation}
where $n_{\rm PBH}(z)$ is the physical number density of PBHs and $L_{\rm PBH}(z)$ is the total Hawking luminosity of an individual PBH. Both quantities may evolve with redshift as the Universe expands and the PBHs lose mass. The luminosity includes the energy carried by all emitted particle species.

To characterize the abundance of PBHs, we introduce the fraction of the dark-matter energy density contained in PBHs at a given redshift~\cite{Green:2020jor},
\begin{equation}\label{eq:PBH_fraction}
f_{\rm PBH}(z)\equiv
\frac{\rho_{\rm PBH}(z)}{\rho_{\rm DM}(z)},
\end{equation}
where $\rho_{\rm PBH}(z)=n_{\rm PBH}(z)M_{\rm PBH}(z)$, in natural units ($\hbar=c=k_B=1$). Then, for a monochromatic PBH population, the corresponding physical number density is
\begin{equation}
n_{\rm PBH}(z)=
\frac{f_{\rm PBH}(z)\rho_{\rm DM}(z)}
{M_{\rm PBH}(z)}.
\end{equation}
Substituting this expression into Eq.~(\ref{eq:PBH_rate}), we obtain
\begin{equation}
\mathcal{Q}_{\rm PBH}(z)=
f_{\rm PBH}(z)\rho_{\rm DM}(z)
\frac{L_{\rm PBH}(z)}{M_{\rm PBH}(z)}.
\end{equation}

Hawking evaporation transfers energy from the PBH population to the emitted particle species. Consequently, the total luminosity per unit physical volume provides a source of energy that may contribute to particle production in the effective microscopic sector.

If a fraction of this emitted energy is transferred to the bosonic sector, it can be interpreted as an energy-injection rate, $\dot\rho_{\rm inj}^{\rm PBH}$, corresponding to the source term entering the particle-production estimate of Eq.~(\ref{eq:gamma}). We therefore introduce an efficiency parameter $0\leq\epsilon(z)\leq1$, such that
\begin{equation}\label{eq:PBH_rhodot}
\dot\rho_{\rm inj}^{\rm PBH}(z)
=
\epsilon(z)\mathcal{Q}_{\rm PBH}(z).
\end{equation}
Here, $\epsilon(z)$ parametrizes the fraction of the total Hawking luminosity that contributes to the production of particles in the effective bosonic sector.

Equation~(\ref{eq:PBH_rhodot}) leads to a concrete application of the particle-production relation introduced in Eq.~(\ref{eq:gamma}). Assuming that the relevant fraction of the Hawking emission is converted into particles belonging to the effective bosonic sector, the corresponding production rate per unit physical volume can be estimated as
\begin{equation}\label{eq:PBH_gamma}
\begin{aligned}
\Gamma_n^{\rm PBH}(z)
&\sim
\frac{\dot\rho_{\rm inj}^{\rm PBH}(z)}
{\langle E\rangle}\\
&=
\frac{\epsilon(z)f_{\rm PBH}(z)\rho_{\rm DM}(z)}
{M_{\rm PBH}(z)}
\frac{L_{\rm PBH}(z)}{\langle E\rangle}.
\end{aligned}
\end{equation}

To illustrate the particle-production mechanism, we consider PBHs with a characteristic Hawking temperature comparable to the energy scale $T_0$ introduced in the microscopic description. For a nonrotating and uncharged black hole, the Hawking temperature is given by
\begin{equation}
T_H=\frac{m_p^2}{8\pi M_{\rm PBH}}.
\end{equation}
As an illustrative benchmark, imposing $T_H\sim T_0$ leads to
\begin{equation}\label{eq:PBH_mass_T0}
M_{\rm PBH}\sim\frac{m_p^2}{8\pi T_0}
\simeq
1.06\times10^{13}\,\mathrm{g}
\left(\frac{1\,\mathrm{GeV}}{T_0}\right).
\end{equation}
Hereafter, conventional astrophysical units are restored in the numerical estimates.

For a fixed bosonic number density, the characteristic energy scale satisfies $T_0\propto g^{-1/3}$. Under this assumption, the characteristic PBH mass scales as $M_{\rm PBH}\propto g^{1/3}$, so that the benchmark mass for $g=2$ is approximately $26\%$ larger than for $g=1$.

To evaluate the particle-production rate, we next consider the Hawking luminosity of an individual PBH. In natural units, the total emitted power is related to its mass-loss rate through $L_{\rm PBH}=-dM_{\rm PBH}/dt$. For a nonrotating and uncharged PBH, the mass-loss rate can be parametrized as
\begin{equation}
\frac{dM_{\rm PBH}}{dt}
\simeq
-5.34\times10^{25}
\frac{\phi(M_{\rm PBH})}{(M_{\rm PBH}/\mathrm{g})^2}
\,\mathrm{g\,s^{-1}},
\end{equation}
where $\phi(M_{\rm PBH})$ accounts for the particle species emitted and their corresponding greybody factors~\cite{MacGibbon:1991tj}.

Using the characteristic mass obtained from $T_H\sim T_0$, the corresponding luminosity becomes
\begin{equation}\label{eq:PBH_luminosity_T0}
L_{\rm PBH}(T_0)\simeq
4.27\times10^{20}
\phi(T_0)
\left(\frac{T_0}{1\,\mathrm{GeV}}\right)^2
\,\mathrm{erg\,s^{-1}}.
\end{equation}
This relation allows us to estimate the characteristic PBH luminosity using the energy scales inferred from the cosmological analysis, as reported in Table~\ref{tab:temperature}. The emission factor $\phi(T_0)$ remains dependent on the particle content accessible at the corresponding Hawking temperature.

Assuming an approximately constant emission factor $\phi$, the remaining evaporation lifetime of a PBH ($\tau_{\rm rem}$), with instantaneous mass $M_{\rm PBH}$ can be estimated as~~\cite{MacGibbon:1991tj}
\begin{equation}
\tau_{\rm rem}\simeq
\frac{M_{\rm PBH}^3}{3\kappa\phi},
\end{equation}
where $\kappa=5.34\times10^{25}\,\mathrm{g^3\,s^{-1}}$. In terms of the characteristic energy scale $T_0$, this expression becomes
\begin{equation}\label{eq:PBH_lifetime_T0}
\tau_{\rm rem}(T_0)\simeq
\frac{2.36\times10^5}{\phi}
\left(\frac{1\,\mathrm{GeV}}{T_0}\right)^3
\,\mathrm{yr}.
\end{equation}

The characteristic energy scales inferred from the cosmological analysis in Table~\ref{tab:temperature} correspond to PBH masses of the order of $10^{12}$--$10^{13}\,\mathrm{g}$, with remaining evaporation lifetimes of the order of $10^3$--$10^4$ years for a representative emission factor $\phi\sim10$. These timescales are considerably shorter than the age of the Universe. Consequently, if these masses were interpreted as the primordial formation masses, the corresponding PBHs would have evaporated in the early Universe.

However, since the energy scales reported in Table~\ref{tab:temperature} for the GST model are evaluated at $z=0$, a particularly interesting scenario is that of PBHs formed with larger initial masses that reach the characteristic masses associated with $T_0$ at low redshifts. Under this interpretation, the inferred masses correspond to the instantaneous masses of PBHs approaching the final stages of their evaporation, potentially providing a source of bosonic particle production in the late Universe. The relevance of this scenario then depends on the abundance of PBHs reaching this evaporation stage at low redshifts and on the fraction of their emitted energy transferred to the effective bosonic sector.

Assuming that the energy transferred to the effective bosonic sector is redistributed according to the relativistic Bose--Einstein distribution introduced in the microscopic description, the average particle energy can be approximated as $\langle E\rangle\simeq2.7~T_0$. This assumption does not imply that the primary Hawking spectrum itself follows such a distribution.

Substituting this relation together with Eqs.~(\ref{eq:PBH_mass_T0}) and (\ref{eq:PBH_luminosity_T0}) into Eq.~(\ref{eq:PBH_gamma}), we obtain
\begin{equation}\label{eq:PBH_gamma_T0}
\begin{aligned}
\Gamma_n^{\rm PBH}(z)
\sim &\,
1.66\times10^{-19}
\epsilon(z)f_{\rm PBH}(z)\phi(T_0)
\\
&\times
\left(
\frac{\rho_{\rm DM}(z)}
{10^{-5}\,\mathrm{GeV\,cm^{-3}}}
\right)
\\
&\times
\left(\frac{T_0}{1\,\mathrm{GeV}}\right)^2
\,\mathrm{cm^{-3}\,s^{-1}}.
\end{aligned}
\end{equation}

Equation~(\ref{eq:PBH_gamma_T0}) establishes an explicit connection between the characteristic energy scale inferred from the cosmological analysis and the particle-production rate associated with PBH evaporation.

In particular, we note that the resulting production rate scales as $\Gamma_n^{\rm PBH}\propto T_0^2$ for fixed values of $\epsilon$, $f_{\rm PBH}$, $\rho_{\rm DM}$, and $\phi$. Consequently, under the fixed bosonic number-density assumption, the production rate scales as $\Gamma_n^{\rm PBH}\propto g^{-2/3}$.

As a numerical illustration, we consider the characteristic energy scales obtained from the joint cosmological analysis of the GST model, including both uniform and Gaussian priors, as reported in Table~\ref{tab:temperature}.

To express the production rate in terms of the cosmological parameters of the GST model, we use the PBH abundance defined in Eq.~(\ref{eq:PBH_fraction}) to introduce a reference-normalized PBH abundance,
\begin{equation}
\widehat{f}_{\rm PBH}(z)\equiv
\frac{\rho_{\rm PBH}(z)}{\rho_{0\rm dm}}
=
f_{\rm PBH}(z)
\frac{\rho_{\rm DM}(z)}{\rho_{0\rm dm}},
\end{equation}
where $\rho_{0\rm dm}$ is the reference dark-matter energy density of the GST model, defined below Eq.~(\ref{eq:24}) as $\rho_{0\rm dm}\equiv\rho_{0\rm crit}\Omega_{0\rm dm}$, with $\rho_{0\rm crit}\equiv 3H_0^2m_p^2/(8\pi)$ being the present critical energy density. This normalization is introduced for numerical convenience and should not be directly identified with the conventional PBH dark-matter fraction.

Using the Friedmann constraint in Eq.~(\ref{eq_Friedmann}), the reference dark-matter energy density can then be expressed as
\begin{equation}\label{eq:rho_dm_ref}
\rho_{0\rm dm}=
\rho_{0\rm crit}
\frac{2(1-\Omega_{0r}-\Omega_{0b})}{2+\alpha}.
\end{equation}

Using the median values of the cosmological parameters obtained from the joint analysis (CC+SNIa+HIIG+QSO) reported in Table~\ref{tab:bf_model}, namely $(h,\Omega_{0b},\alpha)=(0.731,0.293,1.883)$ for uniform priors and $(h,\Omega_{0b},\alpha)=(0.684,0.047,1.074)$ for Gaussian priors, and neglecting the present radiation contribution, we obtain the corresponding reference energy densities $\rho_{0\rm dm}\simeq2.05\times10^{-6}\,\mathrm{GeV\,cm^{-3}}$ and $\rho_{0\rm dm}\simeq3.06\times10^{-6}\,\mathrm{GeV\,cm^{-3}}$, respectively.

Substituting the reference-normalized PBH abundance into Eq.~\eqref{eq:PBH_gamma_T0}, the normalized particle-production rate can be expressed as
\begin{equation}
\begin{aligned}
\frac{\Gamma_n^{\rm PBH}(z)}
{\epsilon(z)\widehat{f}_{\rm PBH}(z)}
\simeq &\,
1.66\times10^{-19}\,\phi(T_0)
\\
&\times
\left(
\frac{\rho_{0\rm dm}}
{10^{-5}\,\mathrm{GeV\,cm^{-3}}}
\right)
\\
&\times
\left(
\frac{T_0}{1\,\mathrm{GeV}}
\right)^2
\mathrm{cm^{-3}\,s^{-1}}.
\end{aligned}
\end{equation}
For a representative emission factor $\phi=10$, we evaluate this expression at $z=0$ using the reference energy densities obtained above and the characteristic energy scales $T_0$ reported in Table~\ref{tab:temperature} for the joint cosmological analysis. The corresponding PBH masses and remaining evaporation lifetimes are calculated using Eqs.~\eqref{eq:PBH_mass_T0} and \eqref{eq:PBH_lifetime_T0}, respectively. The results are summarized in Table~\ref{tab:PBH_results}.

\begin{table*}[t]
\centering
\caption{
Characteristic PBH masses, remaining evaporation lifetimes,
and normalized bosonic particle-production rates obtained
using the characteristic energy scales reported in Table~\ref{tab:temperature}
for the joint cosmological analysis of the GST model.
A representative emission factor $\phi=10$ is assumed.
The results are evaluated at $z=0$ using the median 
values of the cosmological parameters, without propagation
of their uncertainties.
}
\label{tab:PBH_results}
\begin{tabular}{lccccc}
\hline\hline
Priors & $g$ &
$T_0$ &
$M_{\rm PBH}$ &
$\tau_{\rm rem}$ &
$\Gamma_n^{\rm PBH}/(\epsilon\widehat{f}_{\rm PBH})$
\\
& &
$[\mathrm{GeV}]$ &
$[\mathrm{g}]$ &
$[\mathrm{yr}]$ &
$[\mathrm{cm^{-3}\,s^{-1}}]$
\\
\hline
Uniform  & 1 & 2.759 & $3.84\times10^{12}$
& $1.12\times10^3$ & $2.59\times10^{-18}$ \\
Uniform  & 2 & 2.189 & $4.84\times10^{12}$
& $2.25\times10^3$ & $1.63\times10^{-18}$ \\
Gaussian & 1 & 3.067 & $3.46\times10^{12}$
& $8.18\times10^2$ & $4.77\times10^{-18}$ \\
Gaussian & 2 & 2.435 & $4.35\times10^{12}$
& $1.63\times10^3$ & $3.01\times10^{-18}$ \\
\hline\hline
\end{tabular}
\end{table*}

For comparison, an effective particle-production rate associated with the GST model diffusion term can be estimated from Eqs.~\eqref{eq:gamma} and \eqref{eq:Q} as
\begin{equation}
\Gamma_n^{\rm GST}(z)
\sim
-\frac{\dot Q_{\rm GST}(z)}{\langle E\rangle}.
\end{equation}
We now turn to the evaluation of $\dot{Q}_{\rm GST}$. For pressureless dark matter ($p_{\rm dm}=0$), the continuity equation~\eqref{eq:densitynonconserved} reduces to
\begin{equation}
-\dot{Q}_{\rm GST}=\dot{\rho}_{\rm dm}+3H\rho_{\rm dm}.
\end{equation}
Since the dark-matter density in Eq.~\eqref{eq:density_transfer_model} is expressed as a function of redshift, we use the chain rule $\dot{\rho}_{\rm dm}=(d\rho_{\rm dm}/dz)(dz/dt)$. Using the relation $dz/dt=-(1+z)H(z)$, the energy-injection rate can then be expressed as
\begin{equation}
-\dot{Q}_{\rm GST}(z)=H(z)\left[3\rho_{\rm dm}(z)-(1+z)\frac{d\rho_{\rm dm}(z)}{dz}\right].
\end{equation}
Substituting the dark-matter evolution given in Eq.~\eqref{eq:density_transfer_model} and evaluating at $z=0$, we obtain
\begin{equation}
-\dot{Q}_{\rm GST}(0)=H_0\rho_{0\rm dm}\alpha\left(3-\frac{\mu}{2}\right).
\end{equation}
Finally, adopting the average particle energy given in Eq.~\eqref{eq:energy}, the corresponding particle-production rate at $z=0$ becomes
\begin{equation}
\Gamma_n^{\rm GST}(0)
\sim
\frac{H_0\rho_{0\rm dm}\alpha}{2.7T_0}
\left(3-\frac{\mu}{2}\right).
\end{equation}
Using the reference dark-matter energy densities obtained from Eq.~\eqref{eq:rho_dm_ref}, the characteristic energy scales reported in Table~\ref{tab:temperature}, and the median values of the cosmological parameters reported in Table~\ref{tab:bf_model}, including $\mu=0.023$ and $\mu=0.020$ for uniform and Gaussian priors, respectively, we obtain effective particle-production rates in the range $\Gamma_n^{\rm GST}(0)\sim(2.64-4.63)\times10^{-24}\,\mathrm{cm^{-3}\,s^{-1}}$.

Comparing these characteristic rates with the corresponding values reported in Table~\ref{tab:PBH_results}, we find that a PBH-induced production rate of comparable magnitude would require
\begin{equation}
\epsilon(0)\widehat{f}_{\rm PBH}(0)
\sim(0.55-2.84)\times10^{-6},
\end{equation}
for the adopted benchmark $\phi=10$. Since $\epsilon(z)\leq1$, this condition also provides a lower bound on the reference-normalized PBH abundance required in each of the scenarios considered.

These estimates should be understood as conditions for matching the present-day particle-production rates, rather than as evidence for a direct physical identification of Hawking evaporation with the GST model diffusion mechanism.

\subsection{Observational Implications and Constraints}\label{sec:Astro_results}

The characteristic PBH masses obtained in Table~\ref{tab:PBH_results} lie in the range $M_{\rm PBH}\sim(3.46-4.84)\times10^{12}\,\mathrm{g}$, with remaining evaporation lifetimes of the order of $10^3\,\mathrm{yr}$. Under standard Hawking evaporation, PBHs formed with such masses would have evaporated well before the present epoch. Therefore, the masses inferred here could be interpreted as instantaneous masses of PBHs approaching the final stages of their evaporation, potentially originating from populations with initial masses close to the characteristic mass $M_*\simeq5\times10^{14}\,\mathrm{g}$, corresponding to PBHs whose evaporation lifetime is approximately equal to the present age of the Universe~\cite{Carr:2016hva,Auffinger:2022khh}.

Such populations are subject to stringent observational constraints, particularly those arising from the Galactic and extragalactic gamma-ray backgrounds~\cite{Carr:2016hva}. The application of these constraints to the scenario considered here requires distinguishing between the primordial and instantaneous PBH mass distributions, as well as accounting for the fraction of the Hawking emission transferred to the effective bosonic sector.

Nevertheless, the required value of $\epsilon(0)\widehat{f}_{\rm PBH}(0)$ provides a quantitative target for future phenomenological investigations. In particular, an observational upper limit on the reference-normalized PBH abundance below the required value would rule out the considered population as a sufficient source of the present-day GST model particle-production rate, even under the assumption of maximal energy-transfer efficiency.

The PBH evaporation scenario presented here thus illustrates how the characteristic energy scales inferred from the cosmological analysis can be connected to a concrete microscopic particle-production mechanism through Eq.~(\ref{eq:gamma}), and how such a mechanism could be tested against independent astrophysical observations.

A detailed investigation of the PBH mass distribution, its cosmological evolution, the emitted particle spectra, the energy transfer to the effective bosonic sector, and the corresponding observational constraints is beyond the scope of this work and is left for future investigations.

\section{Conclusions} \label{sec:conclusions}

In this work, we reproduced the results of \cite{Alcantara-Perez:2023jbv}, confirming the existence of a MeV emission region for dark energy behaving as a cosmological constant. We then extended this idea to unimodular gravity (UG), a framework compatible with constant particle emission. In its simplest realization, the ST model, the energy emission also occurs at the MeV scale.

From a microscopic perspective, we showed that the intrinsic thermodynamic properties of the bosonic sector lead to an equation of state satisfying $0\leq w_{\mathrm{micro}}\leq 1/3$, which cannot by itself account for the effective dark-energy behavior. This motivates the exploration of particle production as a possible microscopic counterpart of the cosmological diffusion mechanism. In this context, we established a relation between the energy-injection rate and the particle-production rate, Eq. \eqref{eq:gamma}, providing a phenomenological framework to investigate possible microscopic sources of cosmological energy injection.

Building on this, we introduced the GST model, in which a hyperbolic function turns the cosmological constant into dynamical dark energy. To estimate the emission energy, we evaluated the model at $z=0$, which required constraining its free parameters with cosmic chronometers, type Ia supernovae, HII galaxies, and intermediate-luminosity quasars. We considered both uniform and Gaussian priors. The joint analysis yields $\alpha=1.88$ (uniform) and $\alpha=1.07$ (Gaussian), with $\mu=0.02$ in both cases, indicating a smooth transition driven by the $\tanh(x)$ function.

The reconstructed $H(z)$ and $q(z)$ (Figs. \ref{fig:cosmography} and \ref{fig:cosmography_gaussprior}) are consistent with the standard cosmological model at low redshift, while deviations become noticeable as $z$ increases. The behavior of $q(z)$ remains compatible with $\Lambda$CDM under both priors, albeit with subtle differences. These differences affect the age of the Universe: with uniform priors, the age is lower than expected, owing to a higher dimensionless Hubble constant ($h=0.73$), whereas with Gaussian priors, the age matches the $\Lambda$CDM value, since $h=0.68$. Although the model can produce a deceleration phase, constraints do not support it, being only compatible with the standard cosmological model.

Finally, using the median values of the joint analysis, we obtained the energy scale associated with the emitted particles in the GST model: $\sim2.76$GeV for uniform priors and $\sim3.07$GeV for Gaussian priors. These values differ from the MeV scale found for constant dark energy, suggesting that the source of the dynamical dark energy should emit in the GeV region, whereas a cosmological constant emits in the MeV region. Both energy regions are of particular interest from the perspective of particle and astroparticle physics, as they motivate the exploration of possible microscopic mechanisms underlying the energy injection associated with the diffusion term $Q$ in Eq. \eqref{eq:densitynonconserved}. One such possibility is Hawking evaporation of primordial black holes, which could provide a source of particle production in the effective bosonic sector. Other possibilities may involve particles beyond the Standard Model, such as dark photons \cite{Graham:2021ggy} and pseudo-Nambu–Goldstone bosons \cite{AxionLimits}. The connection between these particle candidates and the proposed energy injection mechanism remains an open question.

As an astrophysical application of the proposed particle-production framework, we explored Hawking evaporation of primordial black holes as a potential source of energy injection into the effective bosonic sector. The characteristic energy scales inferred from the GST model correspond to instantaneous PBH masses of $M_{\rm PBH}\sim(3.46-4.84)\times10^{12}\,\mathrm{g}$, with remaining evaporation lifetimes of the order of $10^3$ years for a representative emission factor $\phi=10$. These results motivate a scenario in which PBHs formed with larger initial masses approach the final stages of their evaporation at low redshifts.

By comparing the PBH-induced particle-production rate with that inferred from the GST model diffusion term, we found that matching their present-day rates requires $\epsilon(0)\widehat{f}_{\rm PBH}(0)\sim(0.55-2.84)\times10^{-6}$. This condition provides a quantitative target for future astrophysical investigations and a criterion against which the proposed scenario can be tested. Although the observational viability of such a population remains to be established, our results illustrate how independent astrophysical observations, particularly gamma-ray measurements, could constrain the microscopic origin of the energy injection mechanism associated with dynamical dark energy for this model.

\begin{acknowledgments}
 M.A.G.-A. acknowledges support from catedra Marcos Moshinsky, SECIHTI for the support with the National Research System (SNII) grant and the project 0056 from Universidad Iberoamericana: Nuestro Universo en Aceleraci\'on, energ\'ia oscura o modificaciones a la relatividad general. The numerical analysis was also carried out by {\it Numerical Integration for Cosmological Theory and Experiments in High-energy Astrophysics} (Nicte Ha) cluster at IBERO University, acquired through c\'atedra MM support.  A.H.A. and M.A.G.-A acknowledge partial support from project ANID Vinculaci\'on Internacional FOVI220144. H.M-H. acknowledges support from SECIHTI CBF2023-2024-1630.
\end{acknowledgments}

\bibliography{main}

\begin{thebibliography}{43}%
\makeatletter
\providecommand \@ifxundefined [1]{%
 \@ifx{#1\undefined}
}%
\providecommand \@ifnum [1]{%
 \ifnum #1\expandafter \@firstoftwo
 \else \expandafter \@secondoftwo
 \fi
}%
\providecommand \@ifx [1]{%
 \ifx #1\expandafter \@firstoftwo
 \else \expandafter \@secondoftwo
 \fi
}%
\providecommand \natexlab [1]{#1}%
\providecommand \enquote  [1]{``#1''}%
\providecommand \bibnamefont  [1]{#1}%
\providecommand \bibfnamefont [1]{#1}%
\providecommand \citenamefont [1]{#1}%
\providecommand \href@noop [0]{\@secondoftwo}%
\providecommand \href [0]{\begingroup \@sanitize@url \@href}%
\providecommand \@href[1]{\@@startlink{#1}\@@href}%
\providecommand \@@href[1]{\endgroup#1\@@endlink}%
\providecommand \@sanitize@url [0]{\catcode `\\12\catcode `\$12\catcode
  `\&12\catcode `\#12\catcode `\^12\catcode `\_12\catcode `\%12\relax}%
\providecommand \@@startlink[1]{}%
\providecommand \@@endlink[0]{}%
\providecommand \url  [0]{\begingroup\@sanitize@url \@url }%
\providecommand \@url [1]{\endgroup\@href {#1}{\urlprefix }}%
\providecommand \urlprefix  [0]{URL }%
\providecommand \Eprint [0]{\href }%
\providecommand \doibase [0]{http://dx.doi.org/}%
\providecommand \selectlanguage [0]{\@gobble}%
\providecommand \bibinfo  [0]{\@secondoftwo}%
\providecommand \bibfield  [0]{\@secondoftwo}%
\providecommand \translation [1]{[#1]}%
\providecommand \BibitemOpen [0]{}%
\providecommand \bibitemStop [0]{}%
\providecommand \bibitemNoStop [0]{.\EOS\space}%
\providecommand \EOS [0]{\spacefactor3000\relax}%
\providecommand \BibitemShut  [1]{\csname bibitem#1\endcsname}%
\let\auto@bib@innerbib\@empty
\bibitem [{\citenamefont {Alc{\'a}ntara-P{\'e}rez}\ \emph
  {et~al.}(2023)\citenamefont {Alc{\'a}ntara-P{\'e}rez}, \citenamefont
  {Garc{\'\i}a-Aspeitia}, \citenamefont {Mart{\'\i}nez-Huerta},\ and\
  \citenamefont {Hern{\'a}ndez-Almada}}]{Alcantara-Perez:2023jbv}%
  \BibitemOpen
  \bibfield  {author} {\bibinfo {author} {\bibfnamefont {Y.~B.}\ \bibnamefont
  {Alc{\'a}ntara-P{\'e}rez}}, \bibinfo {author} {\bibfnamefont {M.~A.}\
  \bibnamefont {Garc{\'\i}a-Aspeitia}}, \bibinfo {author} {\bibfnamefont
  {H.}~\bibnamefont {Mart{\'\i}nez-Huerta}}, \ and\ \bibinfo {author}
  {\bibfnamefont {A.}~\bibnamefont {Hern{\'a}ndez-Almada}},\ }\href {\doibase
  10.3390/universe9120513} {\bibfield  {journal} {\bibinfo  {journal}
  {Universe}\ }\textbf {\bibinfo {volume} {9}},\ \bibinfo {pages} {513}
  (\bibinfo {year} {2023})},\ \Eprint {http://arxiv.org/abs/2309.11659}
  {arXiv:2309.11659 [astro-ph.CO]} \BibitemShut {NoStop}%
\bibitem [{\citenamefont {Adame}\ \emph {et~al.}(2025)\citenamefont {Adame}
  \emph {et~al.}}]{DESI:2024hhd}%
  \BibitemOpen
  \bibfield  {author} {\bibinfo {author} {\bibfnamefont {A.~G.}\ \bibnamefont
  {Adame}} \emph {et~al.} (\bibinfo {collaboration} {DESI}),\ }\href {\doibase
  10.1088/1475-7516/2025/07/028} {\bibfield  {journal} {\bibinfo  {journal}
  {JCAP}\ }\textbf {\bibinfo {volume} {07}},\ \bibinfo {pages} {028} (\bibinfo
  {year} {2025})},\ \Eprint {http://arxiv.org/abs/2411.12022} {arXiv:2411.12022
  [astro-ph.CO]} \BibitemShut {NoStop}%
\bibitem [{\citenamefont {Abdul~Karim}\ \emph {et~al.}(2025)\citenamefont
  {Abdul~Karim} \emph {et~al.}}]{DESI:2025zgx}%
  \BibitemOpen
  \bibfield  {author} {\bibinfo {author} {\bibfnamefont {M.}~\bibnamefont
  {Abdul~Karim}} \emph {et~al.} (\bibinfo {collaboration} {DESI}),\ }\href
  {\doibase 10.1103/tr6y-kpc6} {\bibfield  {journal} {\bibinfo  {journal}
  {Phys. Rev. D}\ }\textbf {\bibinfo {volume} {112}},\ \bibinfo {pages}
  {083515} (\bibinfo {year} {2025})},\ \Eprint
  {http://arxiv.org/abs/2503.14738} {arXiv:2503.14738 [astro-ph.CO]}
  \BibitemShut {NoStop}%
\bibitem [{\citenamefont {Riess}\ \emph {et~al.}(1998)\citenamefont {Riess},
  \citenamefont {Filippenko}, \citenamefont {Challis}, \citenamefont
  {Clocchiatti}, \citenamefont {Diercks} \emph {et~al.}}]{Riess:1998}%
  \BibitemOpen
  \bibfield  {author} {\bibinfo {author} {\bibfnamefont {A.~G.}\ \bibnamefont
  {Riess}}, \bibinfo {author} {\bibfnamefont {A.~V.}\ \bibnamefont
  {Filippenko}}, \bibinfo {author} {\bibfnamefont {P.}~\bibnamefont {Challis}},
  \bibinfo {author} {\bibfnamefont {A.}~\bibnamefont {Clocchiatti}}, \bibinfo
  {author} {\bibfnamefont {A.}~\bibnamefont {Diercks}},  \emph {et~al.},\
  }\href {http://stacks.iop.org/1538-3881/116/i=3/a=1009} {\bibfield  {journal}
  {\bibinfo  {journal} {The Astronomical Journal}\ }\textbf {\bibinfo {volume}
  {116}},\ \bibinfo {pages} {1009} (\bibinfo {year} {1998})}\BibitemShut
  {NoStop}%
\bibitem [{\citenamefont {Perlmutter}\ \emph {et~al.}(1999)\citenamefont
  {Perlmutter}, \citenamefont {Aldering}, \citenamefont {Goldhaber},
  \citenamefont {Knop}, \citenamefont {Nugent}, \citenamefont {others},\ and\
  \citenamefont {Project}}]{Perlmutter:1999}%
  \BibitemOpen
  \bibfield  {author} {\bibinfo {author} {\bibfnamefont {S.}~\bibnamefont
  {Perlmutter}}, \bibinfo {author} {\bibfnamefont {G.}~\bibnamefont
  {Aldering}}, \bibinfo {author} {\bibfnamefont {G.}~\bibnamefont {Goldhaber}},
  \bibinfo {author} {\bibfnamefont {R.~A.}\ \bibnamefont {Knop}}, \bibinfo
  {author} {\bibfnamefont {P.}~\bibnamefont {Nugent}}, \bibinfo {author}
  {\bibnamefont {others}}, \ and\ \bibinfo {author} {\bibfnamefont {T.~S.~C.}\
  \bibnamefont {Project}},\ }\href
  {http://stacks.iop.org/0004-637X/517/i=2/a=565} {\bibfield  {journal}
  {\bibinfo  {journal} {The Astrophysical Journal}\ }\textbf {\bibinfo {volume}
  {517}},\ \bibinfo {pages} {565} (\bibinfo {year} {1999})}\BibitemShut
  {NoStop}%
\bibitem [{\citenamefont {Zeldovich}(1968)}]{Zeldovich}%
  \BibitemOpen
  \bibfield  {author} {\bibinfo {author} {\bibfnamefont {Y.~B.}\ \bibnamefont
  {Zeldovich}},\ }\href@noop {} {\bibfield  {journal} {\bibinfo  {journal}
  {Soviet Physics Uspekhi}\ }\textbf {\bibinfo {volume} {11}} (\bibinfo {year}
  {1968})}\BibitemShut {NoStop}%
\bibitem [{\citenamefont {Weinberg}(1989)}]{Weinberg}%
  \BibitemOpen
  \bibfield  {author} {\bibinfo {author} {\bibfnamefont {S.}~\bibnamefont
  {Weinberg}},\ }\href@noop {} {\bibfield  {journal} {\bibinfo  {journal}
  {Reviews of Modern Physics}\ }\textbf {\bibinfo {volume} {61}} (\bibinfo
  {year} {1989})}\BibitemShut {NoStop}%
\bibitem [{\citenamefont {Di~Valentino}\ \emph
  {et~al.}(2021{\natexlab{a}})\citenamefont {Di~Valentino}, \citenamefont
  {Mena}, \citenamefont {Pan}, \citenamefont {Visinelli}, \citenamefont {Yang},
  \citenamefont {Melchiorri}, \citenamefont {Mota}, \citenamefont {Riess},\
  and\ \citenamefont {Silk}}]{DiValentino:2021izs}%
  \BibitemOpen
  \bibfield  {author} {\bibinfo {author} {\bibfnamefont {E.}~\bibnamefont
  {Di~Valentino}}, \bibinfo {author} {\bibfnamefont {O.}~\bibnamefont {Mena}},
  \bibinfo {author} {\bibfnamefont {S.}~\bibnamefont {Pan}}, \bibinfo {author}
  {\bibfnamefont {L.}~\bibnamefont {Visinelli}}, \bibinfo {author}
  {\bibfnamefont {W.}~\bibnamefont {Yang}}, \bibinfo {author} {\bibfnamefont
  {A.}~\bibnamefont {Melchiorri}}, \bibinfo {author} {\bibfnamefont {D.~F.}\
  \bibnamefont {Mota}}, \bibinfo {author} {\bibfnamefont {A.~G.}\ \bibnamefont
  {Riess}}, \ and\ \bibinfo {author} {\bibfnamefont {J.}~\bibnamefont {Silk}},\
  }\href {\doibase 10.1088/1361-6382/ac086d} {\bibfield  {journal} {\bibinfo
  {journal} {Class. Quant. Grav.}\ }\textbf {\bibinfo {volume} {38}},\ \bibinfo
  {pages} {153001} (\bibinfo {year} {2021}{\natexlab{a}})},\ \Eprint
  {http://arxiv.org/abs/2103.01183} {arXiv:2103.01183 [astro-ph.CO]}
  \BibitemShut {NoStop}%
\bibitem [{\citenamefont {Motta}\ \emph {et~al.}(2021)\citenamefont {Motta},
  \citenamefont {Garc\'\i{}a-Aspeitia}, \citenamefont {Hern\'andez-Almada},
  \citenamefont {Maga{\~n}a},\ and\ \citenamefont {Verdugo}}]{Motta:2021hvl}%
  \BibitemOpen
  \bibfield  {author} {\bibinfo {author} {\bibfnamefont {V.}~\bibnamefont
  {Motta}}, \bibinfo {author} {\bibfnamefont {M.~A.}\ \bibnamefont
  {Garc\'\i{}a-Aspeitia}}, \bibinfo {author} {\bibfnamefont {A.}~\bibnamefont
  {Hern\'andez-Almada}}, \bibinfo {author} {\bibfnamefont {J.}~\bibnamefont
  {Maga{\~n}a}}, \ and\ \bibinfo {author} {\bibfnamefont {T.}~\bibnamefont
  {Verdugo}},\ }\href {\doibase 10.3390/universe7060163} {\bibfield  {journal}
  {\bibinfo  {journal} {Universe}\ }\textbf {\bibinfo {volume} {7}},\ \bibinfo
  {pages} {163} (\bibinfo {year} {2021})},\ \Eprint
  {http://arxiv.org/abs/2104.04642} {arXiv:2104.04642 [astro-ph.CO]}
  \BibitemShut {NoStop}%
\bibitem [{\citenamefont {Bamba}\ \emph {et~al.}(2012)\citenamefont {Bamba},
  \citenamefont {Capozziello}, \citenamefont {Nojiri},\ and\ \citenamefont
  {Odintsov}}]{Bamba_2012}%
  \BibitemOpen
  \bibfield  {author} {\bibinfo {author} {\bibfnamefont {K.}~\bibnamefont
  {Bamba}}, \bibinfo {author} {\bibfnamefont {S.}~\bibnamefont {Capozziello}},
  \bibinfo {author} {\bibfnamefont {S.}~\bibnamefont {Nojiri}}, \ and\ \bibinfo
  {author} {\bibfnamefont {S.~D.}\ \bibnamefont {Odintsov}},\ }\href {\doibase
  10.1007/s10509-012-1181-8} {\bibfield  {journal} {\bibinfo  {journal}
  {Astrophysics and Space Science}\ }\textbf {\bibinfo {volume} {342}},\
  \bibinfo {pages} {155} (\bibinfo {year} {2012})}\BibitemShut {NoStop}%
\bibitem [{\citenamefont {Di~Valentino}\ \emph
  {et~al.}(2021{\natexlab{b}})\citenamefont {Di~Valentino} \emph
  {et~al.}}]{DiValentino:2020vhf}%
  \BibitemOpen
  \bibfield  {author} {\bibinfo {author} {\bibfnamefont {E.}~\bibnamefont
  {Di~Valentino}} \emph {et~al.},\ }\href {\doibase
  10.1016/j.astropartphys.2021.102606} {\bibfield  {journal} {\bibinfo
  {journal} {Astropart. Phys.}\ }\textbf {\bibinfo {volume} {131}},\ \bibinfo
  {pages} {102606} (\bibinfo {year} {2021}{\natexlab{b}})},\ \Eprint
  {http://arxiv.org/abs/2008.11283} {arXiv:2008.11283 [astro-ph.CO]}
  \BibitemShut {NoStop}%
\bibitem [{\citenamefont {Di~Valentino}\ \emph
  {et~al.}(2021{\natexlab{c}})\citenamefont {Di~Valentino} \emph
  {et~al.}}]{DiValentino:2020zio}%
  \BibitemOpen
  \bibfield  {author} {\bibinfo {author} {\bibfnamefont {E.}~\bibnamefont
  {Di~Valentino}} \emph {et~al.},\ }\href {\doibase
  10.1016/j.astropartphys.2021.102605} {\bibfield  {journal} {\bibinfo
  {journal} {Astropart. Phys.}\ }\textbf {\bibinfo {volume} {131}},\ \bibinfo
  {pages} {102605} (\bibinfo {year} {2021}{\natexlab{c}})},\ \Eprint
  {http://arxiv.org/abs/2008.11284} {arXiv:2008.11284 [astro-ph.CO]}
  \BibitemShut {NoStop}%
\bibitem [{\citenamefont {Di~Valentino}\ \emph
  {et~al.}(2021{\natexlab{d}})\citenamefont {Di~Valentino} \emph
  {et~al.}}]{DiValentino:2020vvd}%
  \BibitemOpen
  \bibfield  {author} {\bibinfo {author} {\bibfnamefont {E.}~\bibnamefont
  {Di~Valentino}} \emph {et~al.},\ }\href {\doibase
  10.1016/j.astropartphys.2021.102604} {\bibfield  {journal} {\bibinfo
  {journal} {Astropart. Phys.}\ }\textbf {\bibinfo {volume} {131}},\ \bibinfo
  {pages} {102604} (\bibinfo {year} {2021}{\natexlab{d}})},\ \Eprint
  {http://arxiv.org/abs/2008.11285} {arXiv:2008.11285 [astro-ph.CO]}
  \BibitemShut {NoStop}%
\bibitem [{\citenamefont {Di~Valentino}\ \emph
  {et~al.}(2021{\natexlab{e}})\citenamefont {Di~Valentino} \emph
  {et~al.}}]{DiValentino:2020srs}%
  \BibitemOpen
  \bibfield  {author} {\bibinfo {author} {\bibfnamefont {E.}~\bibnamefont
  {Di~Valentino}} \emph {et~al.},\ }\href {\doibase
  10.1016/j.astropartphys.2021.102607} {\bibfield  {journal} {\bibinfo
  {journal} {Astropart. Phys.}\ }\textbf {\bibinfo {volume} {131}},\ \bibinfo
  {pages} {102607} (\bibinfo {year} {2021}{\natexlab{e}})},\ \Eprint
  {http://arxiv.org/abs/2008.11286} {arXiv:2008.11286 [astro-ph.CO]}
  \BibitemShut {NoStop}%
\bibitem [{\citenamefont {Perivolaropoulos}\ and\ \citenamefont
  {Skara}(2022)}]{Perivolaropoulos:2021jda}%
  \BibitemOpen
  \bibfield  {author} {\bibinfo {author} {\bibfnamefont {L.}~\bibnamefont
  {Perivolaropoulos}}\ and\ \bibinfo {author} {\bibfnamefont {F.}~\bibnamefont
  {Skara}},\ }\href {\doibase 10.1016/j.newar.2022.101659} {\bibfield
  {journal} {\bibinfo  {journal} {New Astron. Rev.}\ }\textbf {\bibinfo
  {volume} {95}},\ \bibinfo {pages} {101659} (\bibinfo {year} {2022})},\
  \Eprint {http://arxiv.org/abs/2105.05208} {arXiv:2105.05208 [astro-ph.CO]}
  \BibitemShut {NoStop}%
\bibitem [{\citenamefont {Abdalla}\ \emph {et~al.}(2022)\citenamefont {Abdalla}
  \emph {et~al.}}]{Abdalla:2022yfr}%
  \BibitemOpen
  \bibfield  {author} {\bibinfo {author} {\bibfnamefont {E.}~\bibnamefont
  {Abdalla}} \emph {et~al.},\ }\href {\doibase 10.1016/j.jheap.2022.04.002}
  {\bibfield  {journal} {\bibinfo  {journal} {JHEAp}\ }\textbf {\bibinfo
  {volume} {34}},\ \bibinfo {pages} {49} (\bibinfo {year} {2022})},\ \Eprint
  {http://arxiv.org/abs/2203.06142} {arXiv:2203.06142 [astro-ph.CO]}
  \BibitemShut {NoStop}%
\bibitem [{\citenamefont {Di~Valentino}\ \emph {et~al.}(2025)\citenamefont
  {Di~Valentino} \emph {et~al.}}]{CosmoVerseNetwork:2025alb}%
  \BibitemOpen
  \bibfield  {author} {\bibinfo {author} {\bibfnamefont {E.}~\bibnamefont
  {Di~Valentino}} \emph {et~al.} (\bibinfo {collaboration} {CosmoVerse
  Network}),\ }\href {\doibase 10.1016/j.dark.2025.101965} {\bibfield
  {journal} {\bibinfo  {journal} {Phys. Dark Univ.}\ }\textbf {\bibinfo
  {volume} {49}},\ \bibinfo {pages} {101965} (\bibinfo {year} {2025})},\
  \Eprint {http://arxiv.org/abs/2504.01669} {arXiv:2504.01669 [astro-ph.CO]}
  \BibitemShut {NoStop}%
\bibitem [{\citenamefont {Weinberg}(1972)}]{weinberg1972gravitation}%
  \BibitemOpen
  \bibfield  {author} {\bibinfo {author} {\bibfnamefont {S.}~\bibnamefont
  {Weinberg}},\ }\href {https://books.google.com.mx/books?id=XLbvAAAAMAAJ}
  {\emph {\bibinfo {title} {Gravitation and Cosmology.}}}\ (\bibinfo
  {publisher} {Wiley},\ \bibinfo {year} {1972})\BibitemShut {NoStop}%
\bibitem [{\citenamefont {Ellis}\ \emph {et~al.}(2011)\citenamefont {Ellis},
  \citenamefont {van Elst}, \citenamefont {Murugan},\ and\ \citenamefont
  {Uzan}}]{Ellis:2010uc}%
  \BibitemOpen
  \bibfield  {author} {\bibinfo {author} {\bibfnamefont {G.~F.~R.}\
  \bibnamefont {Ellis}}, \bibinfo {author} {\bibfnamefont {H.}~\bibnamefont
  {van Elst}}, \bibinfo {author} {\bibfnamefont {J.}~\bibnamefont {Murugan}}, \
  and\ \bibinfo {author} {\bibfnamefont {J.-P.}\ \bibnamefont {Uzan}},\ }\href
  {\doibase 10.1088/0264-9381/28/22/225007} {\bibfield  {journal} {\bibinfo
  {journal} {Class. Quant. Grav.}\ }\textbf {\bibinfo {volume} {28}},\ \bibinfo
  {pages} {225007} (\bibinfo {year} {2011})},\ \Eprint
  {http://arxiv.org/abs/1008.1196} {arXiv:1008.1196 [gr-qc]} \BibitemShut
  {NoStop}%
\bibitem [{\citenamefont {Aghanim}\ and\ \citenamefont {et.
  al.}(2020)}]{Planck:2018}%
  \BibitemOpen
  \bibfield  {author} {\bibinfo {author} {\bibfnamefont {N.}~\bibnamefont
  {Aghanim}}\ and\ \bibinfo {author} {\bibnamefont {et. al.}},\ }\href
  {\doibase 10.1051/0004-6361/201833910} {\bibfield  {journal} {\bibinfo
  {journal} {A\&A}\ }\textbf {\bibinfo {volume} {641}},\ \bibinfo {pages} {A6}
  (\bibinfo {year} {2020})}\BibitemShut {NoStop}%
\bibitem [{\citenamefont {Josset}\ \emph {et~al.}(2017)\citenamefont {Josset},
  \citenamefont {Perez},\ and\ \citenamefont {Sudarsky}}]{Josset:2016}%
  \BibitemOpen
  \bibfield  {author} {\bibinfo {author} {\bibfnamefont {T.}~\bibnamefont
  {Josset}}, \bibinfo {author} {\bibfnamefont {A.}~\bibnamefont {Perez}}, \
  and\ \bibinfo {author} {\bibfnamefont {D.}~\bibnamefont {Sudarsky}},\ }\href
  {\doibase 10.1103/PhysRevLett.118.021102} {\bibfield  {journal} {\bibinfo
  {journal} {Phys. Rev. Lett.}\ }\textbf {\bibinfo {volume} {118}},\ \bibinfo
  {pages} {021102} (\bibinfo {year} {2017})},\ \Eprint
  {http://arxiv.org/abs/1604.04183} {arXiv:1604.04183 [gr-qc]} \BibitemShut
  {NoStop}%
\bibitem [{\citenamefont {Garc{\'\i}a-Aspeitia}\ \emph
  {et~al.}(2019)\citenamefont {Garc{\'\i}a-Aspeitia}, \citenamefont
  {Mart{\'\i}nez-Robles}, \citenamefont {Hern{\'a}ndez-Almada}, \citenamefont
  {Maga{\~n}a},\ and\ \citenamefont {Motta}}]{Garcia-Aspeitia:2019yni}%
  \BibitemOpen
  \bibfield  {author} {\bibinfo {author} {\bibfnamefont {M.~A.}\ \bibnamefont
  {Garc{\'\i}a-Aspeitia}}, \bibinfo {author} {\bibfnamefont {C.}~\bibnamefont
  {Mart{\'\i}nez-Robles}}, \bibinfo {author} {\bibfnamefont {A.}~\bibnamefont
  {Hern{\'a}ndez-Almada}}, \bibinfo {author} {\bibfnamefont {J.}~\bibnamefont
  {Maga{\~n}a}}, \ and\ \bibinfo {author} {\bibfnamefont {V.}~\bibnamefont
  {Motta}},\ }\href {\doibase 10.1103/PhysRevD.99.123525} {\bibfield  {journal}
  {\bibinfo  {journal} {Phys. Rev. D}\ }\textbf {\bibinfo {volume} {99}},\
  \bibinfo {pages} {123525} (\bibinfo {year} {2019})},\ \Eprint
  {http://arxiv.org/abs/1903.06344} {arXiv:1903.06344 [gr-qc]} \BibitemShut
  {NoStop}%
\bibitem [{\citenamefont {Linares~Cede{\~n}o}\ and\ \citenamefont
  {Nucamendi}(2021)}]{LinaresCedeno:2020uxx}%
  \BibitemOpen
  \bibfield  {author} {\bibinfo {author} {\bibfnamefont {F.~X.}\ \bibnamefont
  {Linares~Cede{\~n}o}}\ and\ \bibinfo {author} {\bibfnamefont
  {U.}~\bibnamefont {Nucamendi}},\ }\href {\doibase 10.1016/j.dark.2021.100807}
  {\bibfield  {journal} {\bibinfo  {journal} {Phys. Dark Univ.}\ }\textbf
  {\bibinfo {volume} {32}},\ \bibinfo {pages} {100807} (\bibinfo {year}
  {2021})},\ \Eprint {http://arxiv.org/abs/2009.10268} {arXiv:2009.10268
  [astro-ph.CO]} \BibitemShut {NoStop}%
\bibitem [{\citenamefont {Chevallier}\ and\ \citenamefont
  {Polarski}(2001)}]{Chevallier:2000qy}%
  \BibitemOpen
  \bibfield  {author} {\bibinfo {author} {\bibfnamefont {M.}~\bibnamefont
  {Chevallier}}\ and\ \bibinfo {author} {\bibfnamefont {D.}~\bibnamefont
  {Polarski}},\ }\href {\doibase 10.1142/S0218271801000822} {\bibfield
  {journal} {\bibinfo  {journal} {Int. J. Mod. Phys. D}\ }\textbf {\bibinfo
  {volume} {10}},\ \bibinfo {pages} {213} (\bibinfo {year} {2001})},\ \Eprint
  {http://arxiv.org/abs/gr-qc/0009008} {arXiv:gr-qc/0009008} \BibitemShut
  {NoStop}%
\bibitem [{\citenamefont {Linder}(2003)}]{Linder:2003}%
  \BibitemOpen
  \bibfield  {author} {\bibinfo {author} {\bibfnamefont {E.~V.}\ \bibnamefont
  {Linder}},\ }\href {\doibase 10.1103/physrevlett.90.091301} {\bibfield
  {journal} {\bibinfo  {journal} {Physical Review Letters}\ }\textbf {\bibinfo
  {volume} {90}} (\bibinfo {year} {2003}),\
  10.1103/physrevlett.90.091301}\BibitemShut {NoStop}%
\bibitem [{\citenamefont {Moresco}\ \emph {et~al.}(2012)\citenamefont
  {Moresco}, \citenamefont {Cimatti}, \citenamefont {Jimenez},\ and\
  \citenamefont {et. al.}}]{M_Moresco_2012}%
  \BibitemOpen
  \bibfield  {author} {\bibinfo {author} {\bibfnamefont {M.}~\bibnamefont
  {Moresco}}, \bibinfo {author} {\bibfnamefont {A.}~\bibnamefont {Cimatti}},
  \bibinfo {author} {\bibfnamefont {R.}~\bibnamefont {Jimenez}}, \ and\
  \bibinfo {author} {\bibnamefont {et. al.}},\ }\href {\doibase
  10.1088/1475-7516/2012/08/006} {\bibfield  {journal} {\bibinfo  {journal}
  {Journal of Cosmology and Astroparticle Physics}\ }\textbf {\bibinfo {volume}
  {2012}},\ \bibinfo {pages} {006–006} (\bibinfo {year} {2012})}\BibitemShut
  {NoStop}%
\bibitem [{\citenamefont {Moresco}(2015)}]{Moresco_2015}%
  \BibitemOpen
  \bibfield  {author} {\bibinfo {author} {\bibfnamefont {M.}~\bibnamefont
  {Moresco}},\ }\href {\doibase 10.1093/mnrasl/slv037} {\bibfield  {journal}
  {\bibinfo  {journal} {Monthly Notices of the Royal Astronomical Society:
  Letters}\ }\textbf {\bibinfo {volume} {450}},\ \bibinfo {pages} {L16–L20}
  (\bibinfo {year} {2015})}\BibitemShut {NoStop}%
\bibitem [{\citenamefont {Moresco}\ \emph {et~al.}(2016)\citenamefont
  {Moresco}, \citenamefont {Pozzetti}, \citenamefont {Cimatti}, \citenamefont
  {Jimenez}, \citenamefont {Maraston}, \citenamefont {Verde}, \citenamefont
  {Thomas}, \citenamefont {Citro}, \citenamefont {Tojeiro},\ and\ \citenamefont
  {Wilkinson}}]{Moresco_2016}%
  \BibitemOpen
  \bibfield  {author} {\bibinfo {author} {\bibfnamefont {M.}~\bibnamefont
  {Moresco}}, \bibinfo {author} {\bibfnamefont {L.}~\bibnamefont {Pozzetti}},
  \bibinfo {author} {\bibfnamefont {A.}~\bibnamefont {Cimatti}}, \bibinfo
  {author} {\bibfnamefont {R.}~\bibnamefont {Jimenez}}, \bibinfo {author}
  {\bibfnamefont {C.}~\bibnamefont {Maraston}}, \bibinfo {author}
  {\bibfnamefont {L.}~\bibnamefont {Verde}}, \bibinfo {author} {\bibfnamefont
  {D.}~\bibnamefont {Thomas}}, \bibinfo {author} {\bibfnamefont
  {A.}~\bibnamefont {Citro}}, \bibinfo {author} {\bibfnamefont
  {R.}~\bibnamefont {Tojeiro}}, \ and\ \bibinfo {author} {\bibfnamefont
  {D.}~\bibnamefont {Wilkinson}},\ }\href {\doibase
  10.1088/1475-7516/2016/05/014} {\bibfield  {journal} {\bibinfo  {journal}
  {Journal of Cosmology and Astroparticle Physics}\ }\textbf {\bibinfo {volume}
  {2016}},\ \bibinfo {pages} {014–014} (\bibinfo {year} {2016})}\BibitemShut
  {NoStop}%
\bibitem [{\citenamefont {Moresco}\ \emph {et~al.}(2020)\citenamefont
  {Moresco}, \citenamefont {Jimenez}, \citenamefont {Verde}, \citenamefont
  {Cimatti},\ and\ \citenamefont {Pozzetti}}]{Moresco_2020}%
  \BibitemOpen
  \bibfield  {author} {\bibinfo {author} {\bibfnamefont {M.}~\bibnamefont
  {Moresco}}, \bibinfo {author} {\bibfnamefont {R.}~\bibnamefont {Jimenez}},
  \bibinfo {author} {\bibfnamefont {L.}~\bibnamefont {Verde}}, \bibinfo
  {author} {\bibfnamefont {A.}~\bibnamefont {Cimatti}}, \ and\ \bibinfo
  {author} {\bibfnamefont {L.}~\bibnamefont {Pozzetti}},\ }\href {\doibase
  10.3847/1538-4357/ab9eb0} {\bibfield  {journal} {\bibinfo  {journal} {The
  Astrophysical Journal}\ }\textbf {\bibinfo {volume} {898}},\ \bibinfo {pages}
  {82} (\bibinfo {year} {2020})}\BibitemShut {NoStop}%
\bibitem [{\citenamefont {Jiao}\ \emph {et~al.}(2023)\citenamefont {Jiao},
  \citenamefont {Borghi}, \citenamefont {Moresco},\ and\ \citenamefont
  {Zhang}}]{Jiao_2023}%
  \BibitemOpen
  \bibfield  {author} {\bibinfo {author} {\bibfnamefont {K.}~\bibnamefont
  {Jiao}}, \bibinfo {author} {\bibfnamefont {N.}~\bibnamefont {Borghi}},
  \bibinfo {author} {\bibfnamefont {M.}~\bibnamefont {Moresco}}, \ and\
  \bibinfo {author} {\bibfnamefont {T.-J.}\ \bibnamefont {Zhang}},\ }\href
  {\doibase 10.3847/1538-4365/acbc77} {\bibfield  {journal} {\bibinfo
  {journal} {ApJS}\ }\textbf {\bibinfo {volume} {265}},\ \bibinfo {pages} {48}
  (\bibinfo {year} {2023})}\BibitemShut {NoStop}%
\bibitem [{\citenamefont {Tomasetti}\ \emph {et~al.}(2023)\citenamefont
  {Tomasetti}, \citenamefont {Moresco}, \citenamefont {Borghi}, \citenamefont
  {Jiao}, \citenamefont {Cimatti}, \citenamefont {Pozzetti}, \citenamefont
  {Carnall}, \citenamefont {McLure},\ and\ \citenamefont
  {Pentericci}}]{Tomasetti_2023}%
  \BibitemOpen
  \bibfield  {author} {\bibinfo {author} {\bibfnamefont {E.}~\bibnamefont
  {Tomasetti}}, \bibinfo {author} {\bibfnamefont {M.}~\bibnamefont {Moresco}},
  \bibinfo {author} {\bibfnamefont {N.}~\bibnamefont {Borghi}}, \bibinfo
  {author} {\bibfnamefont {K.}~\bibnamefont {Jiao}}, \bibinfo {author}
  {\bibfnamefont {A.}~\bibnamefont {Cimatti}}, \bibinfo {author} {\bibfnamefont
  {L.}~\bibnamefont {Pozzetti}}, \bibinfo {author} {\bibfnamefont {A.~C.}\
  \bibnamefont {Carnall}}, \bibinfo {author} {\bibfnamefont {R.~J.}\
  \bibnamefont {McLure}}, \ and\ \bibinfo {author} {\bibfnamefont
  {L.}~\bibnamefont {Pentericci}},\ }\href {\doibase
  10.1051/0004-6361/202346992} {\bibfield  {journal} {\bibinfo  {journal}
  {A{\&}A}\ }\textbf {\bibinfo {volume} {679}},\ \bibinfo {pages} {A96}
  (\bibinfo {year} {2023})}\BibitemShut {NoStop}%
\bibitem [{\citenamefont {Scolnic}\ \emph {et~al.}(2018)\citenamefont
  {Scolnic}, \citenamefont {Jones}, \citenamefont {Rest},\ and\ \citenamefont
  {et. al.}}]{Scolnic2018-qf}%
  \BibitemOpen
  \bibfield  {author} {\bibinfo {author} {\bibfnamefont {D.~M.}\ \bibnamefont
  {Scolnic}}, \bibinfo {author} {\bibfnamefont {D.~O.}\ \bibnamefont {Jones}},
  \bibinfo {author} {\bibfnamefont {A.}~\bibnamefont {Rest}}, \ and\ \bibinfo
  {author} {\bibnamefont {et. al.}},\ }\href@noop {} {\bibfield  {journal}
  {\bibinfo  {journal} {Astrophys. J.}\ }\textbf {\bibinfo {volume} {859}},\
  \bibinfo {pages} {101} (\bibinfo {year} {2018})}\BibitemShut {NoStop}%
\bibitem [{\citenamefont {Brout}\ \emph {et~al.}(2022)\citenamefont {Brout},
  \citenamefont {Scolnic}, \citenamefont {Popovic},\ and\ \citenamefont {et.
  al.}}]{Brout_2022}%
  \BibitemOpen
  \bibfield  {author} {\bibinfo {author} {\bibfnamefont {D.}~\bibnamefont
  {Brout}}, \bibinfo {author} {\bibfnamefont {D.}~\bibnamefont {Scolnic}},
  \bibinfo {author} {\bibfnamefont {B.}~\bibnamefont {Popovic}}, \ and\
  \bibinfo {author} {\bibnamefont {et. al.}},\ }\href {\doibase
  10.3847/1538-4357/ac8e04} {\bibfield  {journal} {\bibinfo  {journal} {The
  Astrophysical Journal}\ }\textbf {\bibinfo {volume} {938}},\ \bibinfo {pages}
  {110} (\bibinfo {year} {2022})}\BibitemShut {NoStop}%
\bibitem [{\citenamefont {Conley}\ \emph {et~al.}(2010)\citenamefont {Conley},
  \citenamefont {Guy}, \citenamefont {Sullivan},\ and\ \citenamefont {et.
  al.}}]{Conley2010}%
  \BibitemOpen
  \bibfield  {author} {\bibinfo {author} {\bibfnamefont {A.}~\bibnamefont
  {Conley}}, \bibinfo {author} {\bibfnamefont {J.}~\bibnamefont {Guy}},
  \bibinfo {author} {\bibfnamefont {M.}~\bibnamefont {Sullivan}}, \ and\
  \bibinfo {author} {\bibnamefont {et. al.}},\ }\href {\doibase
  10.1088/0067-0049/192/1/1} {\bibfield  {journal} {\bibinfo  {journal} {The
  Astrophysical Journal Supplement Series}\ }\textbf {\bibinfo {volume}
  {192}},\ \bibinfo {pages} {1} (\bibinfo {year} {2010})}\BibitemShut {NoStop}%
\bibitem [{\citenamefont {{Gonz{\'a}lez-Mor{\'a}n}}\ \emph
  {et~al.}(2019)\citenamefont {{Gonz{\'a}lez-Mor{\'a}n}}, \citenamefont
  {{Ch{\'a}vez}}, \citenamefont {{Terlevich}}, \citenamefont {{Terlevich}},
  \citenamefont {{Bresolin}}, \citenamefont {{Fern{\'a}ndez-Arenas}},
  \citenamefont {{Plionis}}, \citenamefont {{Basilakos}}, \citenamefont
  {{Melnick}},\ and\ \citenamefont {{Telles}}}]{GonzalezMoran2019}%
  \BibitemOpen
  \bibfield  {author} {\bibinfo {author} {\bibfnamefont {A.~L.}\ \bibnamefont
  {{Gonz{\'a}lez-Mor{\'a}n}}}, \bibinfo {author} {\bibfnamefont
  {R.}~\bibnamefont {{Ch{\'a}vez}}}, \bibinfo {author} {\bibfnamefont
  {R.}~\bibnamefont {{Terlevich}}}, \bibinfo {author} {\bibfnamefont
  {E.}~\bibnamefont {{Terlevich}}}, \bibinfo {author} {\bibfnamefont
  {F.}~\bibnamefont {{Bresolin}}}, \bibinfo {author} {\bibfnamefont
  {D.}~\bibnamefont {{Fern{\'a}ndez-Arenas}}}, \bibinfo {author} {\bibfnamefont
  {M.}~\bibnamefont {{Plionis}}}, \bibinfo {author} {\bibfnamefont
  {S.}~\bibnamefont {{Basilakos}}}, \bibinfo {author} {\bibfnamefont
  {J.}~\bibnamefont {{Melnick}}}, \ and\ \bibinfo {author} {\bibfnamefont
  {E.}~\bibnamefont {{Telles}}},\ }\href {\doibase 10.1093/mnras/stz1577}
  {\bibfield  {journal} {\bibinfo  {journal} {Monthly Notices of the Royal
  Astronomical Society}\ }\textbf {\bibinfo {volume} {487}},\ \bibinfo {pages}
  {4669} (\bibinfo {year} {2019})},\ \Eprint {http://arxiv.org/abs/1906.02195}
  {arXiv:1906.02195 [astro-ph.GA]} \BibitemShut {NoStop}%
\bibitem [{\citenamefont {Gonz\'alez-Mor\'an}\ \emph
  {et~al.}(2021)\citenamefont {Gonz\'alez-Mor\'an}, \citenamefont {Ch\'avez},
  \citenamefont {Terlevich}, \citenamefont {Terlevich}, \citenamefont
  {Fern\'andez-Arenas}, \citenamefont {Bresolin}, \citenamefont {Plionis},
  \citenamefont {Melnick}, \citenamefont {Basilakos},\ and\ \citenamefont
  {Telles}}]{Gonzalez-Moran:2021drc}%
  \BibitemOpen
  \bibfield  {author} {\bibinfo {author} {\bibfnamefont {A.~L.}\ \bibnamefont
  {Gonz\'alez-Mor\'an}}, \bibinfo {author} {\bibfnamefont {R.}~\bibnamefont
  {Ch\'avez}}, \bibinfo {author} {\bibfnamefont {E.}~\bibnamefont {Terlevich}},
  \bibinfo {author} {\bibfnamefont {R.}~\bibnamefont {Terlevich}}, \bibinfo
  {author} {\bibfnamefont {D.}~\bibnamefont {Fern\'andez-Arenas}}, \bibinfo
  {author} {\bibfnamefont {F.}~\bibnamefont {Bresolin}}, \bibinfo {author}
  {\bibfnamefont {M.}~\bibnamefont {Plionis}}, \bibinfo {author} {\bibfnamefont
  {J.}~\bibnamefont {Melnick}}, \bibinfo {author} {\bibfnamefont
  {S.}~\bibnamefont {Basilakos}}, \ and\ \bibinfo {author} {\bibfnamefont
  {E.}~\bibnamefont {Telles}},\ }\href {\doibase 10.1093/mnras/stab1385}
  {\bibfield  {journal} {\bibinfo  {journal} {MNRAS}\ }\textbf {\bibinfo
  {volume} {505}},\ \bibinfo {pages} {1441} (\bibinfo {year} {2021})},\ \Eprint
  {http://arxiv.org/abs/2105.04025} {arXiv:2105.04025 [astro-ph.CO]}
  \BibitemShut {NoStop}%
\bibitem [{\citenamefont {{Cao, Shuo}}\ \emph {et~al.}(2017)\citenamefont
  {{Cao, Shuo}}, \citenamefont {{Zheng, Xiaogang}}, \citenamefont {{Biesiada,
  Marek}}, \citenamefont {{Qi, Jingzhao}}, \citenamefont {{Chen, Yun}},\ and\
  \citenamefont {{Zhu, Zong-Hong}}}]{ShuoQSO:2017}%
  \BibitemOpen
  \bibfield  {author} {\bibinfo {author} {\bibnamefont {{Cao, Shuo}}}, \bibinfo
  {author} {\bibnamefont {{Zheng, Xiaogang}}}, \bibinfo {author} {\bibnamefont
  {{Biesiada, Marek}}}, \bibinfo {author} {\bibnamefont {{Qi, Jingzhao}}},
  \bibinfo {author} {\bibnamefont {{Chen, Yun}}}, \ and\ \bibinfo {author}
  {\bibnamefont {{Zhu, Zong-Hong}}},\ }\href {\doibase
  10.1051/0004-6361/201730551} {\bibfield  {journal} {\bibinfo  {journal}
  {A\&A}\ }\textbf {\bibinfo {volume} {606}},\ \bibinfo {pages} {A15} (\bibinfo
  {year} {2017})}\BibitemShut {NoStop}%
\bibitem [{\citenamefont {Green}\ and\ \citenamefont
  {Kavanagh}(2021)}]{Green:2020jor}%
  \BibitemOpen
  \bibfield  {author} {\bibinfo {author} {\bibfnamefont {A.~M.}\ \bibnamefont
  {Green}}\ and\ \bibinfo {author} {\bibfnamefont {B.~J.}\ \bibnamefont
  {Kavanagh}},\ }\href {\doibase 10.1088/1361-6471/abc534} {\bibfield
  {journal} {\bibinfo  {journal} {J. Phys. G}\ }\textbf {\bibinfo {volume}
  {48}},\ \bibinfo {pages} {043001} (\bibinfo {year} {2021})},\ \Eprint
  {http://arxiv.org/abs/2007.10722} {arXiv:2007.10722 [astro-ph.CO]}
  \BibitemShut {NoStop}%
\bibitem [{\citenamefont {MacGibbon}(1991)}]{MacGibbon:1991tj}%
  \BibitemOpen
  \bibfield  {author} {\bibinfo {author} {\bibfnamefont {J.~H.}\ \bibnamefont
  {MacGibbon}},\ }\href {\doibase 10.1103/PhysRevD.44.376} {\bibfield
  {journal} {\bibinfo  {journal} {Phys. Rev. D}\ }\textbf {\bibinfo {volume}
  {44}},\ \bibinfo {pages} {376} (\bibinfo {year} {1991})}\BibitemShut
  {NoStop}%
\bibitem [{\citenamefont {Carr}\ \emph {et~al.}(2016)\citenamefont {Carr},
  \citenamefont {Kohri}, \citenamefont {Sendouda},\ and\ \citenamefont
  {Yokoyama}}]{Carr:2016hva}%
  \BibitemOpen
  \bibfield  {author} {\bibinfo {author} {\bibfnamefont {B.~J.}\ \bibnamefont
  {Carr}}, \bibinfo {author} {\bibfnamefont {K.}~\bibnamefont {Kohri}},
  \bibinfo {author} {\bibfnamefont {Y.}~\bibnamefont {Sendouda}}, \ and\
  \bibinfo {author} {\bibfnamefont {J.}~\bibnamefont {Yokoyama}},\ }\href
  {\doibase 10.1103/PhysRevD.94.044029} {\bibfield  {journal} {\bibinfo
  {journal} {Phys. Rev. D}\ }\textbf {\bibinfo {volume} {94}},\ \bibinfo
  {pages} {044029} (\bibinfo {year} {2016})},\ \Eprint
  {http://arxiv.org/abs/1604.05349} {arXiv:1604.05349 [astro-ph.CO]}
  \BibitemShut {NoStop}%
\bibitem [{\citenamefont {Auffinger}(2023)}]{Auffinger:2022khh}%
  \BibitemOpen
  \bibfield  {author} {\bibinfo {author} {\bibfnamefont {J.}~\bibnamefont
  {Auffinger}},\ }\href {\doibase 10.1016/j.ppnp.2023.104040} {\bibfield
  {journal} {\bibinfo  {journal} {Prog. Part. Nucl. Phys.}\ }\textbf {\bibinfo
  {volume} {131}},\ \bibinfo {pages} {104040} (\bibinfo {year} {2023})},\
  \Eprint {http://arxiv.org/abs/2206.02672} {arXiv:2206.02672 [astro-ph.CO]}
  \BibitemShut {NoStop}%
\bibitem [{\citenamefont {Graham}\ \emph {et~al.}(2021)\citenamefont {Graham},
  \citenamefont {Hearty},\ and\ \citenamefont {Williams}}]{Graham:2021ggy}%
  \BibitemOpen
  \bibfield  {author} {\bibinfo {author} {\bibfnamefont {M.}~\bibnamefont
  {Graham}}, \bibinfo {author} {\bibfnamefont {C.}~\bibnamefont {Hearty}}, \
  and\ \bibinfo {author} {\bibfnamefont {M.}~\bibnamefont {Williams}},\ }\href
  {\doibase 10.1146/annurev-nucl-110320-051823} {\bibfield  {journal} {\bibinfo
   {journal} {Ann. Rev. Nucl. Part. Sci.}\ }\textbf {\bibinfo {volume} {71}},\
  \bibinfo {pages} {37} (\bibinfo {year} {2021})},\ \Eprint
  {http://arxiv.org/abs/2104.10280} {arXiv:2104.10280 [hep-ph]} \BibitemShut
  {NoStop}%
\bibitem [{\citenamefont {O'Hare}(2020)}]{AxionLimits}%
  \BibitemOpen
  \bibfield  {author} {\bibinfo {author} {\bibfnamefont {C.}~\bibnamefont
  {O'Hare}},\ }\href {\doibase 10.5281/zenodo.3932430} {\enquote {\bibinfo
  {title} {cajohare/axionlimits: Axionlimits},}\ }\bibinfo {howpublished}
  {\url{https://cajohare.github.io/AxionLimits/}} (\bibinfo {year}
  {2020})\BibitemShut {NoStop}%
\end{thebibliography}%

\end{document}